\documentclass[10pt,twocolumn,a4paper]{article}
\usepackage[margin=1.9cm,top=2.0cm,bottom=2.2cm,columnsep=0.6cm]{geometry}
\usepackage[T1]{fontenc}
\usepackage{mathptmx}
\usepackage{amsmath,amssymb,bm}
\usepackage{graphicx}
\usepackage[numbers,super,sort&compress]{natbib}
\usepackage{caption}
\usepackage[colorlinks=true,linkcolor=blue,citecolor=blue,urlcolor=blue]{hyperref}
\usepackage{fancyhdr}
\usepackage{pdfpages}
\makeatletter
\renewcommand\section{\@startsection{section}{1}{\z@}%
  {10pt plus 2pt minus 2pt}{4pt plus 1pt}{\normalfont\large\bfseries}}
\renewcommand\subsection{\@startsection{subsection}{2}{\z@}%
  {8pt plus 2pt minus 2pt}{2pt plus 1pt}{\normalfont\normalsize\bfseries}}
\renewcommand{\@biblabel}[1]{[\textcolor{blue}{#1}]}
\makeatother

\begin{document}
\makeatletter
\twocolumn[{%
\begin{@twocolumnfalse}
\vspace{4pt}
\noindent\rule{\textwidth}{0.6pt}\par\vspace{10pt}
{\raggedright\fontsize{21}{25}\selectfont\bfseries
Quantum correlation:  Genuine resource of quantum charging advantages\par}
\vspace{10pt}
\noindent\rule{\textwidth}{0.6pt}\par\vspace{10pt}
\noindent
\parbox[t]{4.6cm}{%
\footnotesize
\renewcommand{\arraystretch}{1.35}%
\begin{tabular}{|p{4.3cm}|}
\end{tabular}}\hfill
\parbox[t]{11.6cm}{\raggedright\large
Zi-yi Mai\textsuperscript{1} \& Chang-shui Yu\textsuperscript{1,*}\par}\par
\vspace{14pt}
{\small
\section*{Abstract}
Quantum batteries exploit quantum effects to overcome classical charging
limitations, yet which quantum features actually raise the charging power
remains unsettled. We address this question by studying the charging power
defined as the average ergotropy generation rate under the given
charging-interaction fluctuation. For a battery composed of $n$ identical
cells, we derive an attainable upper bound on the charging power without
quantum correlations, and use it as a zero-advantage benchmark. Measured
against this benchmark, optimal direct charging reaches the maximal
advantage, a square-root growth with the number of cells, while a mediated
protocol in which the battery couples only to a charger approaches the same
bound in the thermodynamic limit. We further show that entanglement is not
required, since separable battery--charger states carrying quantum discord
already exceed the benchmark. These results establish a quantitative way to
identify a genuine quantum charging advantage and clarify the roles of
inter-cell and battery--charger correlations.\par}
\vspace{14pt}
\end{@twocolumnfalse}
}]
\makeatother
\begingroup
\renewcommand\thefootnote{}
\footnotetext{\textsuperscript{1}School of Physics, Dalian University of
Technology, Dalian 116024, China. \textsuperscript{*}e-mail:
ycs@dlut.edu.cn}
\endgroup

Quantum batteries (QBs) harness quantum effects to overcome classical charging limitations, enabling super-extensive scaling of charging power with the number of storage units, termed a quantum charging advantage (QCA)  \cite{PhysRevLett.118.150601,PhysRevB.102.245407,PhysRevResearch.4.043150,PhysRevB.105.115405,PhysRevE.104.024129,vjft-c6fp}. Since the original QB proposal \cite{PhysRevE.87.042123}, research has addressed ergotropy \cite{Allahverdyan_2004,PhysRevLett.125.180603,PhysRevLett.111.240401,PhysRevLett.125.040601,PhysRevLett.122.047702,PhysRevA.107.012207,PhysRevResearch.2.023095,PhysRevLett.131.030402,PhysRevLett.130.210401,PhysRevE.102.042111,jmmt-qyg6,d9k1-75d4}, charging speed and power optimization \cite{PhysRevB.98.205423,PhysRevE.106.054119,PhysRevA.107.032203,PhysRevResearch.4.L022017,PhysRevA.106.062609,PhysRevResearch.5.013155,PhysRevLett.127.100601,fnv6-yqmk,PhysRevA.109.022210}, and quantum speed limits for energy deposition \cite{Mandelstam1991,PhysRevLett.110.050402,PhysRevA.106.042436,PhysRevA.110.022425}, demonstrating that inter-cell entanglement and collective coherence can enhance charging performance beyond that of independent-cell protocols \cite{PhysRevA.106.042601,PhysRevE.100.032107,PhysRevB.111.085410,shi2025,sun2026,595w-rwr4}.

Various QBs have been proposed to pursue high charging power, such as Dicke collective coupling \cite{PhysRevLett.120.117702,PhysRevB.98.205423,PhysRevB.99.205437,PhysRevB.109.235432,10.3389/fphy.2022.1097564}, spin chain many-body interactions \cite{PhysRevA.97.022106,PhysRevB.100.115142}, Su-Schrieffer-Heeger model \cite{PhysRevResearch.4.013172} and multi-mode bosonic cavities \cite{PhysRevA.110.022226}.  These charging protocols can be broadly  divided into two categories. Direct charging protocols (DCPs) require the QB to undergo unitary evolution without coupling to any auxiliary system.  Mediated charging protocols (MCPs) rely on  auxiliary systems, called chargers, that supply energy to the QB through battery-charger interactions \cite{PhysRevB.98.205423,PhysRevLett.132.090401,43n6-rnj3}. The two classes of charging protocols are sketched in Fig.~\ref{fig_sketch} (a) and (b), respectively.  However, in many proposed QBs, the apparent power enhancement relies on coupling strengths that increase with the number of battery units. Such enhancement can be significantly weakened or even vanish under a uniform normalization of driving resources \cite{RevModPhys.96.031001,PhysRevResearch.2.023113}.  In particular, the charging advantage of the harmonic-oscillator QBs arises from nonlinear coupling \cite{kzvn-dj7v,10.1063.5.0156618}. In DCPs, QCA is commonly assessed against parallel charging \cite{Binder_2015,PhysRevLett.128.140501,PhysRevLett.118.150601}, namely, a protocol in which all cells are charged independently and simultaneously.
For Sachdev–Ye–Kitaev (SYK) batteries \cite{PhysRevB.111.075138}, Ref. \cite{PhysRevLett.125.236402} explicitly compares with parallel charging and links the super-extensive power to inter-cell entanglement.
However, whether parallel charging for general DCPs without quantum correlation is optimal remains unproven, which could overestimate QCA. In contrast to DCPs, few MCP studies explicitly addressed battery-charger correlation in charging power enhancement. Recently, super-extensive scaling of the power density has been reported in an open-system charging protocol based on dark states, with the enhancement attributed to battery–charger entanglement \cite{PhysRevApplied.14.024092}. A trade-off between the battery–charger entanglement and extractable work was uncovered in a central spin QB with a $\sqrt{N_c}$ power scaling gain \cite{PhysRevB.104.245418}. Battery–charger entanglement and coherence are necessary for charging an empty battery, but the entanglement can negatively affect the extractable work \cite{PhysRevLett.129.130602}. These studies reveal important connections between battery-charger correlation and charging performance or work extraction. Can quantum correlations between battery and charger constitute an independent source of QCA? How can the QCA be characterized?

In this work, we address these questions by systematically establishing the charging power limits for a universal multi-cell QB with a fixed charging  fluctuation constraint.  We derive an attainable upper bound on the charging power for the charging protocol with no quantum correlation (NQC).  Meanwhile, we present a classical protocol to achieve the NQC bound. With the NQC bound as the zero-advantage benchmark, we propose QCA as the ratio of the charging power to the benchmark. We prove that the optimal DCP can realize the maximum QCA ($\Gamma=\sqrt n$) for a general charging protocol (GCP) through the inter-cell correlations. In addition, we present an MCP that exhibits QCA solely through battery-charger quantum correlation without any inter-cell correlation,  follows an approximate $\Gamma\sim\sqrt n$ scaling law,  and exactly reaches the GCP bound in the thermodynamic limit. We also find that the quantum correlation without entanglement can also exhibit QCA. Thus we show that both the inter-cell and battery-charger quantum correlations (including entanglement and beyond) can bring the QCA.

\section*{Results}
\subsection*{Charging power under a fixed fluctuation}
To quantify the charging advantage, we first define the charging power and specify the constraints on charging process for fair comparison.
Consider a battery composed of $n$ identical battery cells described by the Hamiltonian $H_b=\sum_{\alpha=1}^nH_b^\alpha$, where $H_b^\alpha=\sum_{j=0} E_j^\alpha\left\vert E^\alpha_j\right\rangle\left\langle E^\alpha_j\right\vert$ denotes the Hamiltonian of the $\alpha-$th individual cell. Let $H_c$ denote the Hamiltonian of some charger, then the total Hamiltonian of the battery-charger system reads
\begin{equation}\label{H_tot}
   H_{\mathrm{tot}}(t)=H_b+H_c+V(t),
\end{equation}
where $V(t)$ is the charging Hamiltonian acting on the joint Hilbert space of battery-charger system, vanishing outside the charging window $t\in[0,\tau]$.  To quantify the maximally extractable energy from a QB via unitary operations, the ergotropy is defined as $W(\rho)=\mathrm{Tr}H_b\rho-\min_{U\in\mathcal U_b}\left\{\mathrm{Tr}H_b U\rho U^\dagger\right\}$ with $\mathcal U_b$ denoting the set of unitary operators acting on the QB. Thus, one can further define the average charging power in a charging window $[0,t]$ as $P(t)=\frac{W(\rho_t)}{t}$, where $W(\rho_t)$ is the ergotropy at the instant $t$. Later, we adopt the abbreviation $W(t)=W\left[\rho(t)\right]$ to emphasize the time-dependence of the corresponding quantity.

Before the charging, the battery-charger system is prepared in a product state $\rho_{bc}(0)=\rho_b(0)\otimes\rho_{c}(0)$, where $\rho_b(0)=\left\vert E_0\right\rangle\left\langle E_0\right\vert$ denotes the ground state of the battery for the initial state (similarly, $\left\vert E_k\right\rangle$ denotes its $k$th excited state of $H_b$), and $\rho_c(0)$ is the initial state of the charger. The evolving state of the battery is described by the reduced density matrix $\rho_b(t)=\mathrm{Tr}_c U_{bc}(t)\rho_{bc}(0)U_{bc}^\dagger$ with $U_{bc}(t)=\mathcal T\exp\left(-i\int_0^t dsH_{\mathrm{tot}}(s)\right)$, where $\mathrm{Tr}_c$ denotes the partial trace over the degrees of freedom of the charger, and $\rho_c(t)=\mathrm{Tr}_b\rho_{bc}(t)$ is similarly defined for the charger. During the charging, we have two
\textbf{constraints}. (i) The excited energy of each cell is bounded as
\begin{equation}\label{c1}
{\mathrm{Tr}\left[\Pi^\alpha\rho_b\left(H_b^\alpha-\mathbb I_b^\alpha E_0^\alpha\right)\right]}/{\mathrm{Tr}\Pi^\alpha\rho_b}\leq E_{\max}^\alpha-E_0^\alpha,
\end{equation}
where $\Pi^\alpha=\mathbb I_b^\alpha-\Pi_0^\alpha$ denotes the projection operator onto the excited-state subspace for the $\alpha$th cell, with $\Pi_0^\alpha=\sum_{E_j=E_0}\left\vert E_j\right\rangle\left\langle E_j\right\vert$.  Here $E_{\max}^\alpha $ can be an artificially allowable maximal charged energy for any particular purpose. Correspondingly, we suppose there exists a state $\left\vert E_{\max}^\alpha\right\rangle$ satisfying $\left\langle E_{\max}^\alpha\right\vert H_b^\alpha\left\vert E_{\max}^\alpha\right\rangle=E_{\max}^\alpha$ for the $\alpha$th cell,  and constraint (i) immediately yields $\langle E_{\max}\left\vert E_0\right\rangle=0$.  Eq. (\ref{c1}) can further lead to an upper bound on the ergotropy $W(\rho_b(t))\leq W_{\max} =E_{\max} -E_0$ with $E_{\max}=nE_{\max}^\alpha$ and $E_0=nE_0^\alpha$ (see the Supplementary materials (SM) for details). (ii) The fluctuation of the charging interaction is bounded as $\Delta V=\sqrt{\mathrm{Tr}\rho_{bc} V^2-\left(\mathrm{Tr}\rho_{bc} V\right)^2}\leq V_{\max}$. The fluctuation $\Delta V$ can be roughly understood as the constraint on evolution speed (theorem 2 in SM).  In addition, replacing the fluctuation constraint (ii) by a spectral norm constraint on the charging Hamiltonian leaves the results essentially unchanged (see the SM, sec. IV).

\begin{figure}[htbp]
\centering
\includegraphics[width=0.5\textwidth]{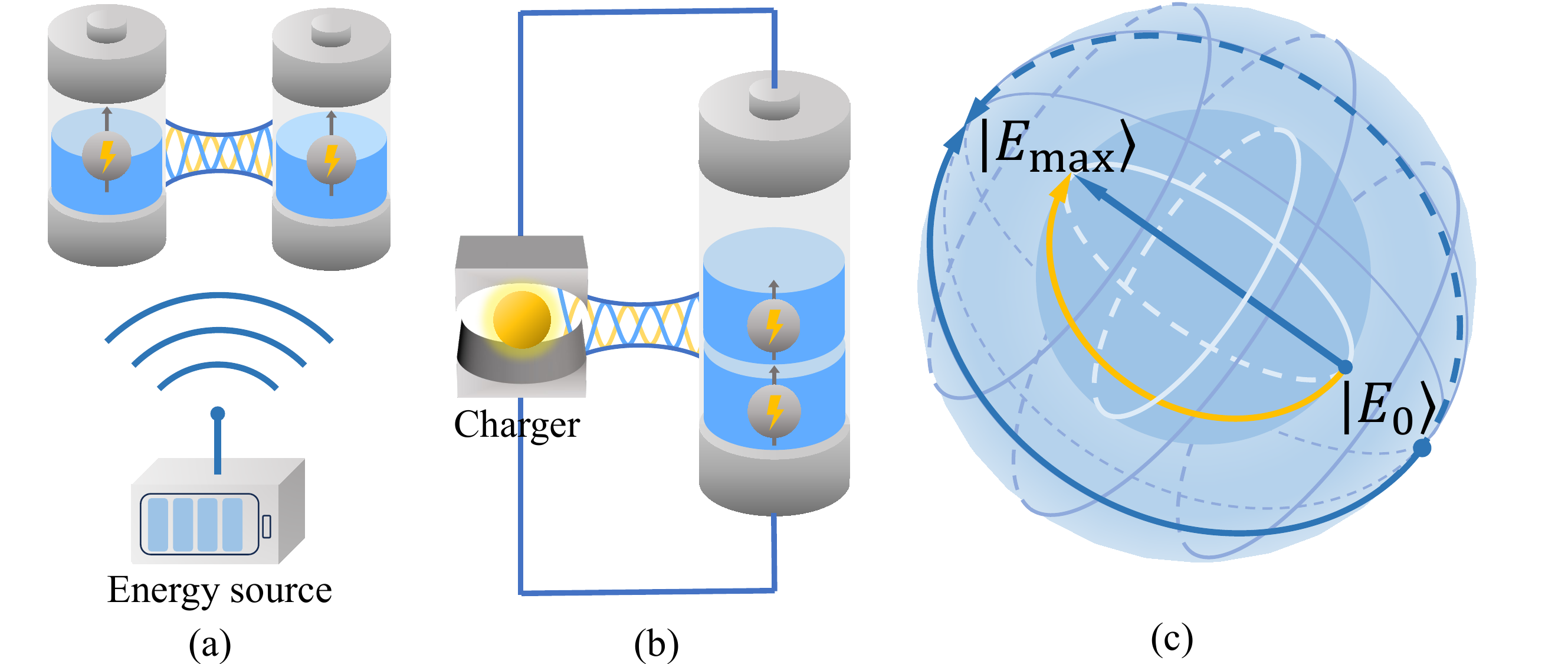}
\caption{Schematic diagram of (a) the DCP, (b) the MCP, and (c) the evolution trajectories of the optimal protocols in state space. The entangled lines connecting the two cells represent their quantum correlation in (a) and (b). In (a), two cells are charged by an external field radiated from an energy source. In (b), the battery acquires energy through interaction with the charger. In (c), the yellow and blue curves on the inner sphere denote the geodesics connecting the ground state and the maximally excited state, corresponding to the optimal DCP and MCP, respectively. The geodesics in the battery space are obtained by tracing over the degrees of freedom of charger for the geodesics in the battery-charger space (the great circle on the outer sphere). The battery geodesics can also be obtained by mixing two great circles with equal weight, without entanglement during the charging process.
 }\label{fig_sketch}
\end{figure}

\subsection*{An attainable bound without quantum correlations}
We now ask how fast a battery can be charged when quantum correlation is absence during charging. Consider the charging power of NQC protocols, in which there is no  quantum correlation in the battery–charger system including all the cells and the charger during charging, thus the battery–charger state can be written in a product form $\rho_{bc}(t)=\left[\otimes_{\alpha=1}^n\left\vert\Psi_{b}^\alpha(t)\right\rangle\left\langle\Psi_{b}^\alpha(t)\right\vert\right]\otimes \rho_c(t)$ (a proof is given in the SM).  Under this NQC condition, one can find that  the charging power $P_{nqc}(t)$ of NQC protocols has an attainable upper bound given as follows.

\textbf{Theorem 1 (NQC bound)} The charging power of any NQC protocol under the above constraints is upper bounded by
\begin{equation}\label{qsl_lcp}
  P_{nqc}(t)\leq P_{\max}^{nqc}=\frac{V_{\max}W(t)}{\sqrt{n}\arcsin\sqrt{W(t)/W_{\max}}},
\end{equation}
where  $W(t)$ is the transient ergotropy. The maximum power can be achieved by the local charging Hamiltonian
\begin{equation}\label{lcp_V}
V=\frac{V_{\max}}{\sqrt n}\sum_{\alpha=1}^n\left(\sigma^\alpha_y\cos W_{\max}^\alpha t+\sigma_x^\alpha\sin W_{\max}^\alpha t\right)
\end{equation}
for $\alpha=1,2,...,n$, where $\sigma_{x,y,z}^\alpha$ are the Pauli operators in the two-level subspace spanned by $\left\vert E_0^\alpha\right\rangle$ and $\left\vert E^\alpha_{\max}\right\rangle$  with $E^\alpha_0$ and $E^\alpha_{\max}$ denoting the corresponding energies, and $W_{\max}^\alpha=E^\alpha_{\max}-E^\alpha_0$.

\textbf{Proof sketch.} We begin by considering a more general class of battery–charger states of the form
\begin{equation}\label{nqc_state}
\rho_{bc}(t)=\sum_j q_j|\Psi_b^j(t)\rangle\langle\Psi_b^j(t)|\otimes\rho_c^j(t),
\end{equation}
where $q_j\geq0$ are time-independent probabilities, and each branch state is given by $|\Psi_b^j(t)\rangle=\otimes_{\alpha=1}^n|\Psi_b^{\alpha,j}(t)\rangle$, with $\rho_c^j(t)$ denoting an arbitrary charger state. The reduced state of the $\alpha$-th cell is thus $\rho_b^\alpha(t)=\sum_jq_j|\Psi_b^{\alpha,j}(t)\rangle\langle\Psi_b^{\alpha,j}(t)|$.

At any instant $t$ during charging, constraint (i) implies $w_\alpha/W_{\max}^\alpha\leq\sum_jq_j\sin^2D^{\alpha,j}$, with $w_\alpha=\mathrm{Tr}\rho_b^\alpha(t)H_b^\alpha-E_0^\alpha$ and $D^{\alpha,j}=\arccos|\langle E_0^\alpha|\Psi_b^{\alpha,j}(t)\rangle|$. Since $g(x)=(\arcsin\sqrt{x})^2$ is increasing and convex, applying $g$ and then Jensen's inequality gives $g(w_\alpha/W_{\max}^\alpha)\leq\sum_jq_jg(\sin^2D^{\alpha,j})=\sum_jq_j(D^{\alpha,j})^2$. Summing over $\alpha$ yields $ng[W(t)/W_{\max}]\leq ng[\sum_{\alpha=1}^n w_\alpha/(nW_{\max}^\beta)]\leq\sum_{\alpha=1}^n g(w_\alpha/W_{\max}^\alpha)\leq\sum_{\alpha,j}q_j(D^{\alpha,j})^2$, where the first inequality follows from $W(t)\leq\sum_\alpha w_\alpha$ and the monotonicity of $g$, the second from Jensen's inequality over $\alpha$. Next, we move to the interaction picture with respect to $H_b+H_c$, which leaves $D^{\alpha,j}$ unchanged. The triangle inequality bounds each Bures distance $D^{\alpha,j}$ by the quantum Fisher information (QFI) integrated along the evolution path. Additivity for product states equates the sum of the cell QFIs to the total QFI of branch $\left\vert\Psi_b^j\right\rangle$, and contractivity under partial trace bounds the latter by the energy fluctuation of that branch.  Combining these results yields $\sum_{\alpha,j}q_j(D^{\alpha,j})^2\leq t\int_0^t ds\,\sum_jq_j[\Delta V_{bc}^j(s)]^2$. The total fluctuation bounds the branch-averaged fluctuation, and hence constraint (ii) implies $\sum_jq_j(\Delta V_{bc}^j)^2\leq V_{\max}^2$. Combining these inequalities yields $\sqrt{ng[W(t)/W_{\max}]}\leq tV_{\max}$, namely, the charging power $P(t)=W(t)/t$ satisfies the bound in Eq. (\ref{qsl_lcp}). Since the above class of states in Eq. (\ref{nqc_state}) includes all NQC protocols, the derived bound applies to any NQC charging protocol, which completes the proof. Further details are provided in the SM.

To show the Hamiltonian Eq. (\ref{lcp_V}) saturates the NQC bound in Eq. (\ref{qsl_lcp}), one can calculate
the instantaneous ergotropy of the $\alpha-$th cell as $W^\alpha(t)=W_{\max}^\alpha\sin^2\left(\frac{V_{\max}t}{\sqrt n}\right)$ (Details are provided in the SM), so the charging time can be solved as $t=\frac{\sqrt n}{V_{\max}}\arcsin\sqrt{\frac{W^\alpha(t)}{W_{\max}^\alpha}}$. Hence one can directly find the charging power as $P_{nqc}(t)=\frac{W(t)}{t}=P^{nqc}_{\max}$, which means that the maximal charging power $P_{\max}^{nqc}$ is achieved.  \hfill $\square$

\subsection*{The NQC bound attained by a classical spin battery}
Before proceeding, we consider a classical analogue of the quantum battery. Quantum advantage generally refers to performance beyond classical limits. Here, QCA denotes the charging power gained through quantum correlations. It will be seen that later, since classical charging can attain the NQC bound, any enhancement beyond this benchmark necessarily requires quantum correlations. To meet the constraints for QB, we consider a classical spin battery with each cell described by a three-dimensional vector
$ \mathbf{S}^\alpha(t)=(S^\alpha_x(t),S^\alpha_y(t),S^\alpha_z(t))$,
$ |\mathbf{S}^\alpha(t)|=1$. The single-cell Hamiltonian reads  $H_0^{\mathrm{cl}}
    =
    E^\alpha_0+\frac{W_{\max}^\alpha}{2}(1-S_z^\alpha)$. $E^\alpha_0$ and $E^\alpha_{\max}$ denote the minimum and
maximum energies of the classical battery, which are attained at
$    \mathbf{S}^\alpha_0=(0,0,1)$ and
$\mathbf{S}^\alpha_{\mathrm{max}}=(0,0,-1)$, respectively. This corresponds to the constraint (i). However, there are two natural extensions of constraint (ii)  to the classical case. One is to limit the phase-space orbit velocity corresponding to the deterministic trajectory, and the other is to limit the Fisher-Rao speed \cite{Rao1945} corresponding to the ensemble understanding. In both cases, we show that for an expected ergotropy $W$, the driving interaction \begin{equation}
V^\alpha_{\text{d}}(t) = \frac{-2V_{\text{max}}}{\sqrt n}\left(\cos\frac{W_{\max} t}{2}\,S^\alpha_x + \sin\frac{W_{\max} t}{2}\,S^\alpha_y\right)
\end{equation} can drive the classical spin system to attain the NQC bound $P_{\max}^{nqc}$. The detailed process is given in the SM.

Theorem 1 shows the maximal and achievable charging power for the charging process without quantum correlation present. We also demonstrate that the NQC bound can be attained by the classical battery. This means that once the NQC bound is exceeded, the quantum correlation has played its role in the process. In other words, the charging process with quantum correlation demonstrates its QCA. Of course, if the NQC bound is not broken, that does not necessarily imply the absence of quantum correlations in the charging process. For example, the NQC bound applies to protocols following Eq. (\ref{nqc_state}), which can be seen as the result of combining NQC protocols through classical channels. The state in Eq. (\ref{nqc_state}) can exhibit non-zero quantum discord, since its branches are not required to be mutually orthogonal. Nevertheless, this discord does not produce charging power beyond the NQC bound. In this sense, we can present a criterion to detect the QCA for a charging protocol under our previous two constraints, which is given in the following rigorous way.

\textbf{Definition 1.}-The QCA of a charging protocol with the expected ergotropy $W(t)$ at time $t$   can be measured by the extent to which the ratio $\Gamma$ of its charging power $P(t)$ and the NQC bound exceeds $1$ with
\begin{equation}\label{GQA}
  \Gamma=\frac{P(t)}{P^{nqc}_{\max}}=\frac{\sqrt{n}\arcsin\sqrt{W(t)/W_{\max}}}{V_{\max}t}.
\end{equation}

Definition 1 indicates that $\Gamma >1$ yields the QCA.
For some specific QBs, the charging time $t$ uniquely determines the ergotropy of the battery, hence $\Gamma$ is merely a function of the ergotropy $W(t)$ of the battery.  With this definition, one can further study the QCA of various charging protocols.

\subsection*{Direct charging and the root-$n$ ceiling}
With the NQC benchmark established, we now derive a general bound on the charging power and determine the maximum enhancement achievable through quantum correlations. For a general charging protocol (GCP) subject to our constraints, it means that we do not impose any further restriction on the battery-charger state during the charging. Thus one can also find an upper bound for GCPs.

\textbf{Theorem 2 (GCP bound)} For a GCP governed by the total Hamiltonian in Eq. (\ref{H_tot}), provided that the battery gains an amount of ergotropy $W(t)$, the charging power limit is upper bounded as
\begin{equation}\label{qsl}
  P(t)\leq P_{\max}(t)=\frac{V_{\rm max}W(t)}{\arcsin\sqrt{{W(t)}/{W_{\max}}}}.
\end{equation}
So the maximum QCA of GCP is
\begin{equation}\label{GQA_max}
  \Gamma\leq\Gamma_{\max}=\sqrt n.
\end{equation}

\textbf{Proof sketch.} As in the proof of Theorem 1, constraint (i) first yields a Bures distance bound on ergotropy, $\sqrt{g\left[W(t)/W_{\max}\right]}\leq D=\arccos\sqrt{\left\langle E_0\right\vert\rho_b(t)\left\vert E_0\right\rangle}$, and the triangle inequality then relates $D$ to the integrated QFI along the evolution trajectory of QBs, $D\leq\frac{1}{2}\int_0^t ds\sqrt{\mathcal F_b(s)}$. By the contractivity of QFI under partial trace, the QFI is bounded by the energy fluctuations of the battery-charger system $\mathcal F_b\leq 4\left(\Delta V\right)^2$. Under resource constraint (ii) $\Delta V\leq V_{\max}$, integrating over $[0,t]$ yields $\sqrt{g\left[W(t)/W_{\max}\right]}\leq V_{\max}t$.
Substituting Eq. (\ref{qsl}) into the definition of the QCA in Eq. (\ref{GQA}) immediately completes the proof. The details are in SM.\hfill $\square$

Theorem 2 provides upper bounds on the charging power and the QCA. Next we find the exact charging protocol to achieve the GCP bound.

\textbf{Theorem 3} The GCP bound can be attained by the direct charging interaction
\begin{equation}\label{dcp_opt}
V_{opt}=iV_{\max}\left[e^{-i\left(H_b-E_0\mathbb I_b\right)t}\vert  E_{\max}\rangle\langle E_{0}\vert-h.c.\right]
\end{equation}
with $\mathbb I_b$ the identity acting on the battery space .
In contrast, the MCPs cannot achieve the GCP bound for a battery with a non-degenerate ground state throughout any finite, continuous charging interval.

\textbf{Proof sketch.}  As shown in the SM, the bound Eq. (\ref{GQA_max}) is saturated in a finite charging time interval if the state follows a geodesic in the state space  under the interaction picture (shown as Fig. \ref{fig_sketch}), for which the battery-charger state takes the form
\begin{equation}\label{geodesics}
\left\vert\Psi_{bc}(t)\right\rangle= \left[c_0\left\vert E_0\right\rangle+c_1 e^{-iH_b t}\left\vert E_{\max}\right\rangle\right] e^{-iH_ct}\left\vert \Psi_c\right\rangle,
\end{equation}
where $c_0=e^{-iE_0 t}\cos (V_{\max}t)$, $c_1=\sin (V_{\max}t)$,
and $\left\vert \Psi_c\right\rangle$ is an arbitrary time-independent pure state in the Hilbert space of the charger.
In particular, SM shows that the interaction Hamiltonian Eq. (\ref{dcp_opt}) generates the above quantum state, which indicates  the GCP bound attained by the Hamiltonian in Eq. (\ref{dcp_opt}).

In addition, the SM demonstrates that saturating the GCP bound throughout the charging process necessarily requires the charger to establish no correlation with the battery and conserve its energy, which contradicts the definition of the MCP.  Therefore, we can assert that in finite-size QBs,  no MCP can attain the GCP bound throughout such an interval for finite $n$ cells with a nondegenerate ground state.
\hfill$\square$

Eq. (\ref{geodesics}) clearly shows that the battery is entangled, and one can find that the entanglement among cells with a non-degenerate ground state is necessary to achieve the maximum QCA within a finite, continuous interval, when $\left\vert E_{\max}\right\rangle$ contains excited states of multiple cells. In this sense, a direct result is that there is no QCA under our definition in the single-cell QB, in which case the NQC bound is reduced to the GCP bound. Such a conclusion is also consistent with the intuitive observation that there is no quantum correlation in a single body.

\subsection*{Charging advantage induced by battery-charger entanglement}
We have demonstrated that entanglement among the cells without the charger present, can inspire the QCA and achieve the GCP bound.
Does this mean that the battery-charger correlation is harmful, as discussed in Ref. \cite{PhysRevLett.129.130602}? Next we will show that  the battery-charger correlation can positively promote the QCA in a MCP.

\textbf{Theorem 4} Let $E_0$ and $E_1$ denote the ground-state and $1$st-excited-state energies of a QB. For  MCPs, if the battery state is diagonal in a fixed basis containing $\left\vert E_0\right\rangle$,
one can obtain the upper bound of the charging power as
\begin{equation}\label{qsl_Ib}
  P(t)\leq P_{\max}^{bcq}=\begin{cases}
            \frac{V_{\max}W(t)}{\arcsin\sqrt{\frac{W(t)}{\Delta}}}, &  W(t)\leq \frac{\Delta}{2}, \\
            \frac{V_{\max}W(t)}{\arcsin\sqrt{\frac{W(t)+\delta}{W_{\max}+\delta}}}, & {otherwise},
          \end{cases}
\end{equation}
where $\Delta=E_{\max} -E_1$ and $\delta=E_1-E_0$. The inequality can be saturated by the battery-charger entangled state without any quantum correlation among the battery cells.

\textbf{Proof sketch.} For a battery state diagonal in a basis containing $|E_0\rangle$, let $p_0=p_0(t)=\langle E_0|\rho_b(t)|E_0\rangle$ denote the ground-state population.   Constraint (i) gives $\operatorname{Tr}\rho_bH_b\leq p_0E_0+(1-p_0)E_{\max}$, while minimizing the passive-state energy over the spectrum at fixed $p_0$ gives $\operatorname{Tr}\rho_{\rm ps}H_b\geq\max\{p_0,1-p_0\}E_0+\min\{p_0,1-p_0\}E_1$. Subtracting these bounds yields $W(t)\leq (1-p_0)\Delta$ for $p_0\geq 1/2$ and $W(t)\leq W_{\max}-p_0\left[W_{\max}+\delta\right]$ otherwise, where the right-hand sides of these inequalities are just functions of $p_0(t)$. As a consequence, one can establish the inequality connecting the ergotropy and geometric distance
$\sqrt{g\left[W(t)/\Delta\right]}\leq D=\arccos\sqrt{p_0}$ for $W(t)\leq\Delta/2$ and $\sqrt{g\left[(W+\delta)/(W_{\max}+\delta)\right]}\leq D$ otherwise. The rest is similar to the proof of Theorem 2, where the QFI chain gives $D\leq V_{\max}t$. This completes the proof, and further details are provided in the SM.

To achieve  $P_{\max}^{bcq}$, let the charger be initially prepared in its excited state $\vert\Psi_c(0)\rangle=\vert E_{\max}\rangle_c$ with the maximal excited energy $E_{\max}$. During the charging, the battery-charger  interaction is described as \cite{kzvn-dj7v}
\begin{equation}\label{V_mcp}
V_{opt}^{mcp}=V_{\max}\left(\vert E_{\max}\rangle_b\langle E_0\vert\otimes\vert E_0\rangle_c\langle E_{\max}\vert+h.c.\right).
\end{equation}
The battery state after charging reads
\begin{equation}
    \left\vert\Psi_{bc}(t)\right\rangle=C(t)\vert E_0\rangle_b\left\vert E_{\max}\right\rangle_c-iS(t)\vert E_{\max}\rangle_b\left\vert E_{0}\right\rangle_c,\label{rhot_mcp}
\end{equation}
with $C(t)=\cos(V_{\max}t)$ and $S(t)=\sin{V_{\max}t}$. Thus the internal energy of the battery $\mathrm{Tr}\rho_b(t)H_b=E_0+W_{\max}\sin^2(V_{\max}t)$ equals the ergotropy of the optimal DCP in Eq. (\ref{geodesics}), whereas the ergotropy of this MCP is reduced by the passive-state energy
\begin{equation}
\mathrm{Tr}\rho_{ps}H_b-E_0=\begin{cases}
    &\delta\sin^2(V_{\max}t), t\in\left[0,\frac{\tau}{4}\right]\\
    &\delta\cos^2(V_{\max}t),  t\in\left(\frac{\tau}{4},\frac{\tau}{2}\right]
\end{cases}
\end{equation}
with $\tau=\frac{\pi}{V_{\max}}$.
Subtracting it from the internal energy gives
\begin{equation}
  W(t)=\begin{cases}
         \Delta\sin^2(V_{\max}t), &  t\in[0,\frac{\tau}{4}] \\
        \tilde{W}_{\max} \sin^2(V_{\max}t)-\delta, & t\in\left(\frac{\tau}{4},\frac{\tau}{2}\right]
       \end{cases} \label{pror}
\end{equation}
with $\tilde{W}_{\max}=W_{\max}+\delta$. Eq. ({\ref{pror}}) shows $W(t)/t=P_{\max}^{bcq}$. It is obvious that the state $\left\vert\Psi_{bc}(t)\right\rangle$ is a battery-charger entangled state, but the battery's state $\rho_b=C^2\left\vert E_0\right\rangle\left\langle E_0\right\vert+ S^2\left\vert E_{\max}\right\rangle\left\langle E_{\max}\right\vert$ is  separable without quantum correlation.

In fact, there is another equivalent MCP-assisted DCP.  Let the charger be initially prepared in the ground state $\left\vert E_0\right\rangle_c$ as the assisting system. Consider the battery and the charger as a new battery with $n+1$ cells. Applying the direct charging interaction in Eq. (\ref{dcp_opt}), one will obtain an entangled state of the $n+1$ cells. Tracing over the charger, the state of the original battery will become the same as the above $\rho_b$. So the same conclusion can be obtained again. \hfill $\square$

The QCA of the MCP in Theorem 4  directly indicates $\Gamma_{bcq}=P^{bcq}_{\max}/P^{nqc}_{\max}(t)>1$ for $n>2$ cells, which is generally less than the GCP bound. In particular, $\Gamma_{bcq}\to\sqrt{n-1}$ in the shallow-charging limit, while $\Gamma_{bcq}=\sqrt n$ at full charge for all $n$ . However, if the ground state of the battery is degenerate,  one can take $E_1=E_0$ and $W_{\max}=\Delta=E_{\max}-E_0$,  so that the GCP bound can be attained  with  $\Gamma_{bcq}=\Gamma_{\max}=\sqrt{n}$.  Moreover, if all the cells are uniformly charged, the charging power can also reach the GCP bound for large $n$, i.e., $\lim_{n\to\infty}P_{\max}^{bcq}/P_{\max}=1$. In other words, the optimal MCP achieves the maximum QCA in the thermodynamic limit. Thus Theorem 4 shows that the QCA can be generated solely by the quantum correlation between the battery and the charger, without any quantum correlations among the cells.

\subsection*{Charging advantage without entanglement}
QCAs in all the mentioned cases are actually induced by quantum entanglement. Can quantum correlation without entanglement induce QCA?  Let the battery be initially at the ground state $\left\vert  E_0\right\rangle$ and the charger be a two-level system $H_c= E_g\left\vert g\right\rangle\left\langle g\right\vert+E_e\left\vert e\right\rangle\left\langle e\right\vert$ with its initial state in $\rho_c(0)=\frac{1}{2}\left(\left\vert g\right\rangle\left\langle g\right\vert+\left\vert e\right\rangle\left\langle e\right\vert\right)$. To charge the battery to an excited state $\left\vert E_{\max}\right\rangle_b$, consider the charging interaction
\begin{equation}\label{V_mcp2}
V_{opt}^{adc}=V_{\max}\left[ie^{-i\overline H_bt}\left\vert E_{\max}\right\rangle_b\left\langle E_0\right\vert+h.c.\right]\otimes \sigma^z_c
\end{equation}
with $\overline H_b=H_b-E_0\mathbb I$. Then the battery-charger state after charging reads
\begin{equation}\label{rhobc_adc}
    \rho_{bc}(t)=\frac{1}{2}[\left\vert\Psi_b^+\right\rangle\left\langle\Psi_b^+\right\vert\left\vert g\right\rangle\left\langle g\right\vert
    +\left\vert\Psi_b^-\right\rangle\left\langle\Psi_b^-\right\vert\left\vert e\right\rangle\left\langle e\right\vert]
\end{equation}
in the interaction picture, where $\left\vert\Psi_b^{\pm}\right\rangle=C(t)\left\vert E_0\right\rangle\pm S(t)\left\vert E_{\max}\right\rangle$. The state in Eq. (\ref{rhobc_adc}) is always separable and generally exhibits nonzero quantum discord, and saturates the bound Eq. (\ref{qsl_Ib}). Thus we find that the quantum correlation without entanglement can also induce QCA.

\subsection*{ No QCA in the anharmonic bosonic QB}
We first revisit the anharmonic bosonic QB proposed in \cite{kzvn-dj7v} composed of two harmonic oscillators, with $H_{b}=\omega b^\dagger b$ and $H_c=N\omega c^\dagger c$ denoting the battery's and the charger's Hamiltonian, respectively. The charger is initially prepared in the Fock state $\left\vert\Psi_c(0)\right\rangle=\left\vert 1\right\rangle$. The charging Hamiltonian is $V=g_N\left[c^\dagger b^N+h.c.\right]$  with the normalized coupling strength $g_N=\frac{V_{\max}}{\sqrt{N!}}$, so that $\Delta V=V_{\max}$. The battery state evolves within the two-level subspace spanned by the ground state $\left\vert E_0\right\rangle$ and the $N-$photon state $\left\vert N\right\rangle$. In this case, one can select the excited energy bound for the single cell $E_{\max}=N\omega$ and the ground-state energy $E_0=0$, which gives the battery capacity $W_{\max}=N\omega$. The ergotropy is bounded by the internal energy as  $W_{\mathrm{A}}(t)\leq\mathrm{Tr}\rho_b(t)H_b-E_0=W_{\max}\sin^2\left(V_{\max}t\right)$, so we have $P_{\mathrm{A}}(t)\leq P_{\max}^{nqc}$, i.e., $\Gamma_{\mathrm{A}}\leq 1$. Thus the charging of this QB exhibits no QCA under our framework. Most importantly, one can find that the locally driving interaction $V=\frac{V_{\max}}{\sqrt{N!}}\left(b^Ne^{iN\omega t}+h.c.\right)$  with the fluctuation $\Delta V=V_{\max}$ can achieve the NQC bound $P(t)=P_{\max}^{nqc}\geq P_{\mathrm{A}}$ without introducing any quantum correlation.  In contrast,  Ref. \cite{kzvn-dj7v} attributes the genuine QCA to the power gain of the $N$th-order coupling relative to the first-order coupling between oscillators, i.e., a nonlinear interaction.

\begin{figure}[htbp]
\centering
\includegraphics[width=0.51\textwidth]{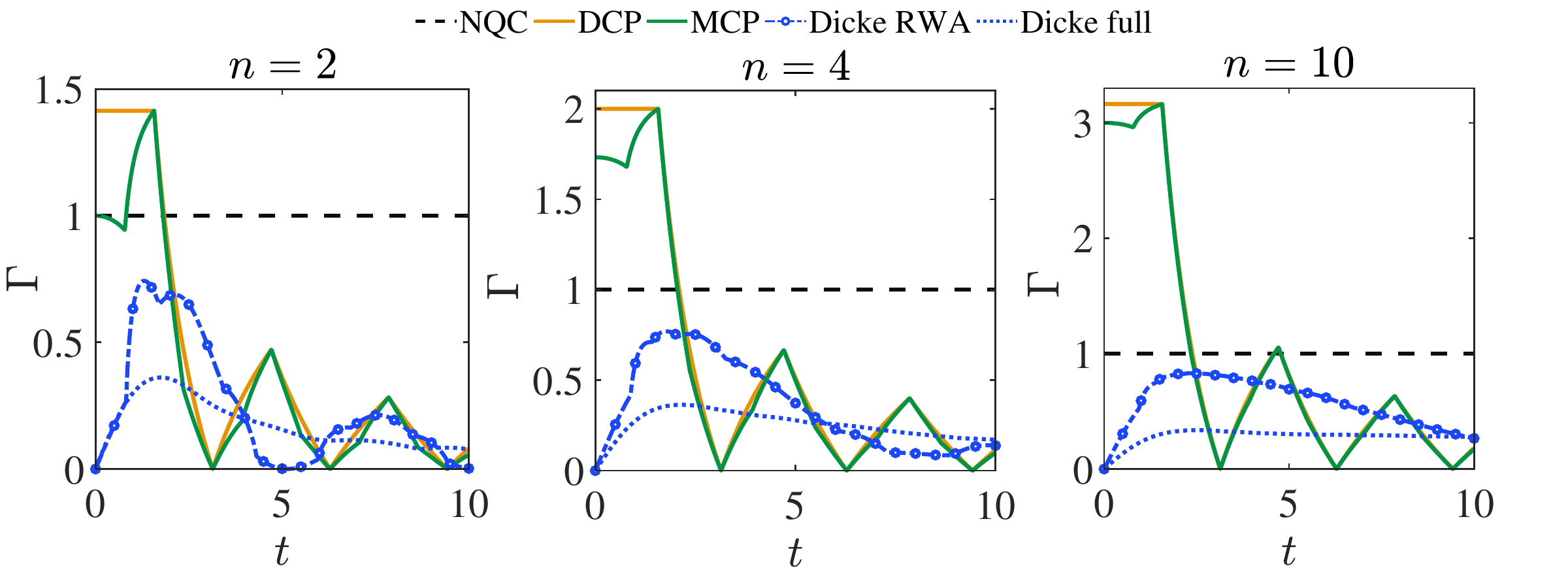}
\caption{QCA at different charging times $t$ for $n=2,4,10$ cells. The gold solid lines, green solid lines, blue dot-dashed lines (with circular mark), blue dotted lines without markers, and black dashed lines correspond to the DCP, MCP, Dicke model with RWA, Dicke model without RWA, and the optimal NQC protocol, respectively. The energy fluctuation limit is set to $V_{\max}=2$ for all protocols.}
\label{num_fig}
\end{figure}
\subsection*{Spin batteries charged by four protocols}
Consider a battery system consisting of $n$ spin cells with the Hamiltonian $H_b={\omega}J_z$ with $J_{x,y,z}=\frac{1}{2}\sum_{\alpha=1}^n\sigma_{x,y,z}^\alpha$. Let  $E_{\max}^\alpha=\omega/2$ as the maximal eigenvalue of the cell's Hamiltonian, then the capacity is $W_{\max}=n\omega$ for the total battery. The charger system is a single-mode optical cavity with $H_c=\omega b^\dagger b$ and $b(b^\dagger)$ the annihilation (creation) operator. Assume the battery-charger system is initially prepared in the state $\rho_{bc}(0)=\left\vert\Psi_{bc}(0)\right\rangle\left\langle\Psi_{bc}(0)\right\vert$ with the product state $\left\vert\Psi_{bc}(0)\right\rangle=\left\vert -\frac{n}{2}\right\rangle\otimes\left\vert n\right\rangle$, the battery is in the ground state, and the charger carries $n$ photons. We consider four protocols, the DCP where $V_{dcp}=V_{\max}/n!\left[\left(J_+\right)^ne^{-in\omega t}+h.c.\right]$  with $J_{\pm}=J_x\pm iJ_y$ \cite{PhysRevLett.118.150601}. The MCP where $V_{mcp}=V_{\max}/(n!)^{3/2}\left[(J_+)^nb^n+h.c.\right]$ \cite{kzvn-dj7v}, the Dicke battery $V_{\mathrm{dicke}}^{\mathrm{full}}=gJ_x(b+b^\dagger)$ \cite{PhysRevLett.120.117702}, and the Dicke battery with interaction under the rotating-wave approximation $V_{\mathrm{dicke}}^{\mathrm{RWA}}=\frac{g}{2}(J_+b+\mathrm{h.c.})$ \cite{10.3389/fphy.2022.1097564}, where $g$ denotes the coupling strength between the battery and charger.

As shown in Fig. \ref{num_fig}, the optimal DCP (gold) saturates the GCP bound at $\Gamma=\sqrt n$ throughout a single charging cycle, with the plateau rising from $\sim1.4$ for $n=2$ to $\sim3.2$ for $n=10$, consistent with $\sqrt n$ scaling. The optimal MCP (green) is non-monotonic. It starts near $\sqrt{n-1}$, dips in the shallow-charging regime, rises past the equal-population point into the deep-charging regime, and meets the DCP plateau at full charge.
For the Dicke battery, both the RWA (marked by circles) and the full (dotted) curves stay below $\Gamma\lesssim0.7$ for all $n$. Our numerical results reproduce the $\sqrt{n}$ scaling of the optimal DCP,  consistent with the collective-charging enhancement \cite{PhysRevLett.118.150601} based on parallel charging as the reference. The latter raises the optimal DCP to the level of the optimal GCP. The optimal MCP proposed in this work traces the same geometric path as the anharmonic bosonic QB in Ref.~\cite{kzvn-dj7v}. The difference in physical implementation leads to different QCAs. Correspondingly, the anharmonic bosonic battery shows no QCA, while the spin battery demonstrates QCA under the optimal MCP. For the Dicke battery, the absence of QCA is qualitatively consistent with the bound on the charging power derived in \cite{PhysRevResearch.2.023113}. In the weak-coupling regime that bound scales linearly with $n$, so that no QCA arises. This agreement, however, does not carry over to the strong-coupling regime. A bound that is not saturated may lie far above the actual charging power \cite{10.1063/5.0313289}, and therefore cannot by itself certify a QCA. To avoid this ambiguity, we directly compare the actual charging power with an attainable NQC benchmark, and our numerical results show that the Dicke battery exhibits no QCA for $n<10$. We further show in the SM that, within the rotating-wave approximation, the Dicke model exhibits no QCA during the early stage of charging.

\subsection*{Discussion}
We have studied the average ergotropy generation rate as the charging power of a quantum battery under a fixed charging fluctuation. By deriving an attainable upper bound on the charging power without quantum correlations, we have established a zero-advantage benchmark. Since a classical charging protocol can saturate this bound, any enhancement beyond it must arise from quantum correlations.

Inter-cell quantum correlations enable the optimal direct charging protocol to reach the maximum advantage scaling $\Gamma\sim\sqrt{n}$. Battery–charger correlations provide an independent source of advantage in mediated charging. For these protocols, we derive a separate upper bound on the charging power and show that it can be attained asymptotically in the thermodynamic limit. Entanglement is not required for this advantage. A separable battery–charger state carrying quantum discord can also exceed the benchmark, showing that non-entangled quantum correlations alone can enhance the charging power.

The classical and spin-battery examples illustrate why an attainable benchmark is necessary. Different charging protocols produce different advantages when evaluated against the same reference, while the Dicke battery shows no advantage for $n<10$. These results clarify the distinct roles of inter-cell and battery–charger correlations and provide a quantitative way to assess quantum charging advantage through extractable work.

The preceding results are derived under the constraint on a fixed charging fluctuation.  This choice fixes the quantitative magnitude of the QCA, while the qualitative conclusions survive a change of the constraint to the spectrum width of the charging Hamiltonian (see the SM). What does change is the level at which the benchmark is defined. If local operations are taken as the benchmark, the advantage is overestimated at the later stage of charging, since a non-local operation can realize the same correlation-free process with a smaller Hamiltonian norm.

\section*{Data availability}The data and code that support the findings of this work are available from the corresponding author
upon reasonable request.

\bibliographystyle{naturemag}
\bibliography{reference}

\section*{Acknowledgments}
This work was supported by the National Natural Science Foundation of China under Grant No.~12575009.

\section*{Author contributions}
Z.-y.M. conceived the original idea. C.-s. Y. generalized
the idea. Z.-y.M. carried out the detailed calculations. Both authors contributed to the writing of the manuscript.

\section*{Competing interests}
The authors declare no competing interests.

\clearpage


\section*{Supplementary material}

# Supplemental Materials:
# Quantum correlation: Genuine resource of quantum charging advantages


Zi-yi Mai, and Chang-shui Yu[*]

*School of Physics, Dalian University of Technology, Dalian 116024, P.R. China*



These supplementary materials provide detailed derivations, intermediate steps, and extended discussions that have not been fully elaborated in the main text. The content is divided into four sections, structured as follows. In the first section, we introduce the model of a quantum battery, the key concepts underlying this framework, and the constraints that need to be satisfied during charging to fairly compare the charging power across different protocols. In the second section, we derive the charging power limits for different charging protocols and their attainability, including charging protocols without quantum correlation, general charging protocols, and classical charging protocols, in order to establish an evaluation framework for quantum advantage, and present the maximal scale of quantum advantage. In addition, we show how quantum correlations bring quantum advantages in entanglement-free scenarios. In the third section, we study the quantum advantages under some specific charging protocols through numerical simulations. In the fourth section, we present the charging power limit under the spectrum width constraint on the charging Hamiltonian, and establish an evaluation framework for quantum advantage. Furthermore, we demonstrate that establishing a zero advantage benchmark at the protocol and process levels will result in differences in quantum advantage.


## CONTENTS



## I. SETUP

In this work, we consider quantum batteries (QBs) consisting of $n$ identical cells each with an intrinsic Hamiltonian

$$H_b^\alpha = \sum_{j \geq 0} E_j^\alpha |E_j^\alpha\rangle\langle E_j^\alpha|, \ \alpha = 1, 2, ..., n, \tag{1}$$

where the energies are arranged in an ascending order $E_j^\alpha \leq E_k^\alpha$ for $j \leq k$. Note that the forms of the intrinsic Hamiltonian of different cells are consistent, and the superscript $\alpha$ labels the quantities related to the cell, distinguishing from that related to the total battery. Consequently, the intrinsic Hamiltonian of the total battery reads

$$H_b = \sum_{\alpha=1}^{n} H_b^\alpha \equiv \sum_{j=0} E_j |E_j\rangle\langle E_j|, \tag{2}$$

where $E_j$ is the $j-$th eigenvalue of $H_b$. In particular, $E_0 = \sum_{\alpha=1}^{n} E_0^\alpha = nE_0^\alpha$. We do not rule out the possibility of degeneracy of the ground state, where $|E_0\rangle$ specifically refers to a ground state that the battery is prepared in before charging. A crucial concept for the QBs is the ergotropy, quantifying the extractable work of the QBs, which is defined as

$$W\left[\rho_b, H_b\right] = \mathrm{Tr}\rho_b H_b - \min_{U \in \mathcal{U}_b} \mathrm{Tr} U \rho_b U^\dagger H_b = \mathrm{Tr}\rho_b H_b - E_{ps}, \tag{3}$$

where $\rho_b$ is the density matrix used to describe the state of QBs, $\mathcal{U}$ is the set of all unitary operators acting on the Hilbert space of the QBs, and Tr denotes the trace operation. We refer to the portion of internal energy other than the ergotropy as passive energy $E_{ps}$.

An auxiliary system, called the charger, is introduced during charging. For the purpose of transferring energy from the charger to the QBs via battery-charger interaction, meaning that the charger carries non-zero initial energy, i.e.,

$$\mathrm{Tr}\rho_c(0) H_c > \lambda_{\min}(H_c), \tag{4}$$

where $\rho_c(t)$ is the density matrix describing the state of the charger at the instant $t$, $H_c$ is the intrinsic Hamiltonian of the charger, and $\lambda_{\min}$ denotes the minimum eigenvalue of the Hamiltonian.

The dynamics of the charging is dominated by the charging Hamiltonian $V(t)$ acting on the joint Hilbert space of the battery-charger system, which vanishes outside the charging window $t \in [0, \tau]$. Then the total Hamiltonian of the battery-charger system reads

$$H_{\mathrm{tot}}(t) = H_{\mathrm{sys}} + V(t) = H_b + H_c + V(t), \tag{5}$$

where $H_{\mathrm{sys}} = H_b + H_c$ is the intrinsic Hamiltonian of the battery-charger system. Based on the form of $V(t)$, we divide charging protocols into two categories.

In a direct charging protocol (DCP), the battery undergoes a unitary to receive energy from the external field.

In a mediated charging protocol (MCP), the charging process involves battery–charger correlations or energy transfer from the charger to the battery.

In DCPs and MCPs, external driving field and a charger serve as energy sources for the QB, respectively.

To fairly compare different types of charging protocols, we require that the evolution speed and storage capacity of the battery are limited during charging process. Specifically, the following constraints (i) and (ii) are imposed on the charging protocols, during charging.

(i) the excitation energy stored in each cell is bounded,

$$\frac{\mathrm{Tr}\Pi^\alpha \rho_b \left(H_b^\alpha - E_0^\alpha \mathbb{I}_b^\alpha\right)}{\mathrm{Tr}\Pi^\alpha \rho_b} \leq E_{\max}^\alpha - E_0^\alpha, \ \forall \alpha = 1, 2, ..., n, \tag{6}$$

where $\mathbb{I}_b^\alpha$ is the identity acting on the Hilbert space of the $\alpha-$th cell, $\Pi^\alpha = \mathbb{I}^\alpha - \Pi_0^\alpha$ denotes the projection operator onto the excited state subspace of the $\alpha-$th cell, with $\Pi_0^\alpha = \sum_{E_j^\alpha = E_0^\alpha} \left|E_j^\alpha\right\rangle \left\langle E_j^\alpha\right|$ the projection operator onto the subspace spanned by the ground state of $H_b^\alpha$, and $E_{\max}^\alpha$ is a constant independent of the cell index $\alpha$, which is artificially chosen for actual energy supply demand, and need not be an eigenvalue of $H_b^\alpha$. Eq. (6) states that, conditioned on the cell being charged (i.e., not in the ground state), its conditional average internal energy does not exceed $E_{\max}^\alpha$. For convenience of derivation, we rewrite constraint (i) in a more intuitive form as follows,

$$\begin{aligned}
\sum_{j: E_j^\alpha > E_0^\alpha} \left(E_j^\alpha - E_0^\alpha\right) p_j^\alpha =& \sum_{j \geq 1} \left(E_j^\alpha - E_0^\alpha\right) p_j^\alpha \leq \left(E_{\max}^\alpha - E_0^\alpha\right) \sum_{j: E_j^\alpha \geq E_0^\alpha} p_j^\alpha \\
\leq& \left(E_{\max}^\alpha - E_0^\alpha\right) \sum_{j \geq 1} p_j^\alpha = \left(E_{\max}^\alpha - E_0^\alpha\right) \left(1 - p_0^\alpha\right),
\end{aligned} \tag{7}$$

where the inequality in second line is obtained by the non-negativity of the probability.

Following Eq. (6), the ergotropy of the total battery is upper bounded by

$$
\begin{aligned}
W(t) =& \mathrm{Tr}\rho_b(t)H_b - E_{ps} \leq \mathrm{Tr}\rho_b(t)H_b - nE_0^\alpha = \sum_{\alpha=1}^{n} \left(\mathrm{Tr}\rho_b H_b^\alpha\right) - nE_0^\alpha = \sum_{\alpha=1}^{n} \left(\mathrm{Tr}\rho_b H_b^\alpha - E_0^\alpha\right) \\
=& \sum_{\alpha=1}^{n} \left( p_0^\alpha E_0^\alpha + \sum_{j\geq 1} E_j p_j^\alpha - E_0^\alpha \right) = \sum_{\alpha=1}^{n} \left[ p_0^\alpha E_0^\alpha + \sum_{j\geq 1} E_j p_j^\alpha - \left( p_0^\alpha + \sum_{j\geq 1} p_j^\alpha \right) E_0^\alpha \right] \\
=& \sum_{\alpha=1}^{n} \sum_{j\geq 1} \left( E_j^\alpha - E_0^\alpha \right) p_j^\alpha \leq \sum_{\alpha=1}^{n} \left( E_{\max}^\alpha - E_0^\alpha \right) \left( 1 - p_0^\alpha \right) = \left( E_{\max}^\alpha - E_0^\alpha \right) \left( n - \sum_{\alpha=1}^{n} p_0^\alpha \right) \\
=& (E_{\max} - E_0) \left( 1 - \frac{1}{n} \sum_{\alpha=1}^{n} p_0^\alpha \right) \leq (E_{\max} - E_0)(1 - p_0) \leq E_{\max} - E_0 \equiv W_{\max},
\end{aligned}
\tag{8}
$$

where $W_{\max} = E_{\max} - E_0 = \sum_{\alpha=1}^{n} (E_{\max}^\alpha - E_0^\alpha) = n(E_{\max}^\alpha - E_0)$ can be understood as the capacity of the QBs, and $p_j^\alpha(t) = \langle E_j^\alpha | \rho_b(t) | E_j^\alpha \rangle$ is the population of the $\alpha-$th cell.

It is worth emphasizing that $E_{\max}^\alpha$ is artificially chosen to ensure the battery's ability to store $E_{\max}$ energy for practical demand. We require the existence of pure states $|E_{\max}^\alpha\rangle$ satisfying $\langle E_{\max}^\alpha | H_b^\alpha | E_{\max}^\alpha \rangle = E_{\max}^\alpha$. Under the constraint (i) in Eq. (7), the excited state energy of $|E_{\max}^\alpha\rangle$ is bounded by

$$
\begin{aligned}
E_{\max}^\alpha - E_0^\alpha &= \langle E_{\max}^\alpha | \left( H_b^\alpha - E_0^\alpha \mathbb{I}_b^\alpha \right) | E_{\max}^\alpha \rangle = \sum_{j} p_j^\alpha (E_j^\alpha - E_0^\alpha) \\
&= \sum_{j\geq 1} p_j^\alpha (E_j^\alpha - E_0^\alpha) \leq (E_{\max}^\alpha - E_0^\alpha)(1 - p_0^\alpha) \leq E_{\max}^\alpha - E_0^\alpha,
\end{aligned}
\tag{9}
$$

the equality requires $\Pi_0^\alpha |E_{\max}^\alpha\rangle = 0$. As a consequence, $\langle E_0 | E_{\max} \rangle = 0$ for $|E_{\max}\rangle = \otimes_{\alpha=1}^{n} |E_{\max}^\alpha\rangle$ satisfying $\langle E_{\max} | H_b | E_{\max} \rangle = E_{\max}$. If it does not cause confusion, we call $|E_{\max}\rangle$ the maximally excited state.

(ii) The energy fluctuation of the charging Hamiltonian is limited as

$$
\Delta V \left[ \rho_{bc}(t) \right] = \sqrt{\mathrm{Tr}\rho_{bc}(t)V^2(t) - \left[ \mathrm{Tr}\rho_{bc}(t)V(t) \right]^2} \leq V_{\max}, \tag{10}
$$

where $\rho_{bc}(t) = \mathcal{T} \exp\left( -i \int_0^t ds H_{\mathrm{tot}}(s) \right) \rho_{bc}(0) \left[ \mathcal{T} \exp\left( -i \int_0^t ds H_{\mathrm{tot}}(s) \right) \right]^\dagger$ is the evolving state of the battery-charger system, and $\rho_{bc}(0) = |E_0\rangle\langle E_0| \otimes \rho_c(0)$ with $\rho_c(t)$ the instantaneous reduced state of the charger. Assume that the battery is initially prepared in the ground state and there is no battery-charger correlation before charging.

Before concluding this section, we present the lemmas to be used in the subsequent proof.

**Lemma 1.-** Let the joint Hilbert space be

$$
\mathcal{H} = \left( \otimes_{\alpha=1}^{n} \mathcal{H}_b^\alpha \right) \otimes \mathcal{H}_c, \tag{11}
$$

where superscript $\alpha$ denotes the $\alpha$-th battery cell and the subscript $c$ the charger. Assume that

(i) the initial state is a product of a pure battery ground state and an arbitrary charger state,

$$
\rho_{bc}(0) = \left( \otimes_{\alpha=1}^{n} |E_0^\alpha\rangle\langle E_0^\alpha| \right) \otimes \rho_c(0). \tag{12}
$$

(ii) the evolution of the battery-charger system is generated by a strongly continuous unitary family $U(t)$,

$$
\rho_{bc}(t) = U(t)\rho_{bc}(0)U^\dagger(t), \qquad \lim_{t\to s} \left\| \left[ U(t) - U(s) \right] |\psi\rangle\langle\psi| \right\|_2 = 0 \quad \forall\, |\psi\rangle \in \mathcal{H}, \tag{13}
$$

where $\left\| X \right\|_2 = \sqrt{\mathrm{Tr}X^\dagger X}$ denotes the Hilbert-Schmidt norm.

(iii) at any instant $t$ the joint state is diagonal in a common product basis, i.e., there exist complete orthonormal bases $\left\{ |i_\alpha(t)\rangle \right\}_{i_\alpha}$ of $\mathcal{H}_b^\alpha$ and $\left\{ |c_k(t)\rangle \right\}_k$ of $\mathcal{H}_c$ such that

$$
\rho_{bc}(t) = \sum_{i_1,\ldots,i_n,k} p_{i_1\ldots i_n k}(t) \left( \otimes_{\alpha=1}^{n} |i_\alpha(t)\rangle\langle i_\alpha(t)| \right) \otimes |c_k(t)\rangle\langle c_k(t)|, \qquad p_{i_1\ldots i_n k}(t) \geq 0. \tag{14}
$$

Then the evolving joint state can be expressed as

$$
\rho_{bc}(t) = \left[ \otimes_{\alpha=1}^{n} |\Psi_b^\alpha(t)\rangle\langle\Psi_b^\alpha(t)| \right] \otimes \rho_c(t), \tag{15}
$$

where $|\Psi_b^\alpha(t)\rangle \in \mathcal{H}_b^\alpha$ and a charger state $\rho_c(t)$ acting on $\mathcal{H}_c$. That is, the battery remains in a pure product state and stays decoupled from the charger during charging.

**Proof.-** Fix a non-zero eigenvalue $\lambda_i > 0$ of $\rho_{bc}(0)$ and denote by $\Pi_{\lambda_i}(t)$ its spectrum projection. Since $\rho_{bc}(0)$ is a positive trace-class operator, every non-zero eigenvalue is isolated and of finite degeneracy. The unitary evolution preserves the spectrum, hence $\lambda_i$ remains the same isolated eigenvalue during charging. Enclosing $\lambda_i$ by a simple closed contour $\Gamma_{\lambda_i}$ that contains no other spectrum point, the Riesz projection formula gives

$$\Pi_{\lambda_i}(0) = \frac{1}{2\pi i} \oint_{\Gamma_{\lambda_i}} \frac{dz}{z - \rho_{bc}(0)} = |E_0\rangle \langle E_0| \otimes \left[ \sum_{j=1}^{r_{\lambda_i}} \left|\Psi_c^{\lambda_i,j}(0)\right\rangle \left\langle \Psi_c^{\lambda_i,j}(0)\right| \right], \tag{16}$$

which is the orthogonal projection onto the eigenspace of $\rho_{bc}(0)$ corresponding to $\lambda_i$ with finite degeneracy $r_{\lambda_i}$, and therefore a positive trace-class operator. Then the corresponding projection of $\rho_{bc}(t)$ reads

$$\Pi_{\lambda_i} = U(t)\Pi_{\lambda_i}(0)U^\dagger(t), \tag{17}$$

where $U(t)$ is the evolution operator generated by the driving Hamiltonian $H_b + H_c + V(t)$. We find the following inequality for trace norm $\|X\|_1 = \mathrm{Tr}\sqrt{X^\dagger X}$,

$$\begin{aligned}
\|\Pi_{\lambda_i}(t) - \Pi_{\lambda_i}(s)\|_1 &\leq \sqrt{2r_{\lambda_i}} \, \|\Pi_{\lambda_i}(t) - \Pi_{\lambda_i}(s)\|_2 = \sqrt{2r_{\lambda_i}} \, \left\|\Pi_{\lambda_i}(t) - U(t)\Pi_{\lambda_i}(0)U^\dagger(s) + U(t)\Pi_{\lambda_i}(0)U^\dagger(s) - \Pi_{\lambda_i}(s)\right\|_2 \\
&= \sqrt{2r_{\lambda_i}} \, \left\|U(t)\Pi_{\lambda_i}(0)\left[U^\dagger(t) - U^\dagger(s)\right] + \left[U(t) - U(s)\right]\Pi_{\lambda_i}(0)U^\dagger(s)\right\|_2 \\
&\leq \sqrt{2r_{\lambda_i}} \, \left\|U(t)\Pi_{\lambda_i}(0)\left[U^\dagger(t) - U^\dagger(s)\right]\right\|_2 + \sqrt{2r_{\lambda_i}} \, \left\|\left[U(t) - U(s)\right]\Pi_{\lambda_i}(0)U^\dagger(s)\right\|_2 \\
&= \sqrt{2r_{\lambda_i}} \, \left\|\Pi_{\lambda_i}(0)\left[U^\dagger(t) - U^\dagger(s)\right]\right\|_2 + \sqrt{2r_{\lambda_i}} \, \left\|\left[U(t) - U(s)\right]\Pi_{\lambda_i}(0)\right\|_2 \\
&= 2\sqrt{2r_{\lambda_i}} \, \left\|\left[U(t) - U(s)\right]\Pi_{\lambda_i}(0)\right\|_2 = 2\sqrt{\sum_{j=1}^{r_{\lambda_i}} \left\|\left[U(t) - U(s)\right]|E_0\rangle \langle E_0| \otimes \left|\Psi_c^{\lambda_i,j}\right\rangle \left\langle \Psi_c^{\lambda_i,j}\right|\right\|_2^2},
\end{aligned} \tag{18}$$

where the first and second inequalities are derived from the Cauchy-Schwartz inequalities $\sum_{j=1}^m |x_j| \leq \sqrt{m}\sqrt{\sum_{j=1}^m x_j^2}$ and the triangle inequality of the norm. Let $t \to s$, the strong continuity implies the spectrum projection $\Pi_{\lambda_i}(t)$ is continuous in the trace norm.

$$\lim_{t \to s} \|\Pi_{\lambda_i}(t) - \Pi_{\lambda_i}(s)\|_1 = 0. \tag{19}$$

Define the local reduction of the $\lambda_i$-block on the $\alpha$-th cell,

$$\Pi_{\lambda_i}^\alpha(t) = \mathrm{Tr}_{\bar{\alpha}} \Pi_{\lambda_i}(t), \tag{20}$$

where $\mathrm{Tr}_{\bar{\alpha}}$ denotes the partial trace over all degrees of freedom other than the $\alpha$-th cell. Contractivity of the partial trace in trace norm gives

$$\|\Pi_{\lambda_i}^\alpha(t) - \Pi_{\lambda_i}^\alpha(s)\|_1 \leq \|\Pi_{\lambda_i}(t) - \Pi_{\lambda_i}(s)\|_1, \tag{21}$$

so $\Pi_{\lambda_i}^\alpha(t)$ is likewise trace-norm continuous.

Since $\rho_{bc}(t)$ is diagonal in the common product basis,

$$\rho_{bc}(t) = \sum_{j_1,\cdots,j_n,,k} p_{j_1,\cdots,j_n,k}(t) |j_1 \cdots j_n, c_k\rangle\langle j_1 \cdots j_n, c_k|, \tag{22}$$

the projection $\Pi_{\lambda_i}(t)$ is diagonal in the same basis. Its diagonal entries are 0 or 1 because $\Pi_{\lambda_i}(t)$ is an orthogonal projection. Equivalently, a contour integral of $(z - p_{jk}(t))^{-1}$ around $\Gamma_{\lambda_i}$ contributes 1 when $p_{jk}(t) = \lambda_i$ and 0 otherwise. Writing $|\boldsymbol{j}(t)\rangle = |j_1(t), \cdots, j_n(t)\rangle$ for abbreviation, we have

$$\Pi_{\lambda_i}(t) = \sum_{\boldsymbol{j},k} \epsilon_{\boldsymbol{j}k}^{\lambda_i}(t) \, |\boldsymbol{j}, c_k\rangle\langle \boldsymbol{j}, c_k|, \qquad \epsilon_{\boldsymbol{j}k}^{\lambda_i}(t) \in \{0, 1\}. \tag{23}$$

Taking the partial trace over $\bar{\alpha}$,

$$\Pi^{\alpha}_{\lambda_i}(t) = \sum_{j_\alpha} N^{\lambda_i}_{j_\alpha}(t)\, |j_\alpha\rangle\langle j_\alpha|, \qquad N^{\lambda_i}_{j_\alpha}(t) = \sum_{\boldsymbol{j}\backslash j_\alpha, k} \epsilon^{\lambda_i}_{jk}(t), \tag{24}$$

where the sum runs over all indices other than $j_\alpha$, so that $N^{\lambda_i}_{j_\alpha}(t)$ is a nonnegative integer.

At the initial time the battery state is pure, so

$$\Pi_{\lambda_i}(0) = (\otimes_{\alpha=1}^{n} |E_0^\alpha\rangle\langle E_0^\alpha|) \otimes \Pi^{c}_{\lambda_i}, \tag{25}$$

where $\Pi^{c}_{\lambda_i}$ is the corresponding charger projection. Taking the partial trace over $\bar{\alpha}$ gives

$$\Pi^{\alpha}_{\lambda_i}(0) = r_{\lambda_i}\, |E_0^\alpha\rangle\langle E_0^\alpha|, \tag{26}$$

where

$$r_{\lambda_i} = \mathrm{Tr}\Pi^{\alpha}_{\lambda_i}(0) = \mathrm{Tr}\Pi_{\lambda_i}(0) = \sum_{j_\alpha} N^{\lambda_i}_{j_\alpha}(0) > 0 \tag{27}$$

denotes the degeneracy of the eigenvalue $\lambda_i$ in the initial charger state $\rho_c(0)$, hence $r_{\lambda_i} < \infty$.

Applying the Weyl perturbation inequality, the ordered eigenvalues

$$q_1^{\lambda_i}(t) \geq q_2^{\lambda_i}(t) \geq \cdots \geq 0 \tag{28}$$

of the self-adjoint compact operator $\Pi^{\alpha}_{\lambda_i}(t)$ satisfy

$$\left| q_j^{\lambda_i}(t) - q_j^{\lambda_i}(s) \right| \leq \left\| \Pi^{\alpha}_{\lambda_i}(t) - \Pi^{\alpha}_{\lambda_i}(s) \right\|_{\mathrm{op}}. \tag{29}$$

Furthermore, the trace-norm continuity implies operator-norm continuity due to $\|X\|_{\mathrm{op}} \leq \|X\|_1$, we obtain

$$\lim_{t \to s} \left| q_j^{\lambda_i}(t) - q_j^{\lambda_i}(s) \right| \leq \lim_{t \to s} \left\| \Pi^{\alpha}_{\lambda_i}(t) - \Pi^{\alpha}_{\lambda_i}(s) \right\|_1 = 0, \tag{30}$$

so each $q_j^{\lambda_i}(t)$ is continuous. We show by contradiction that the second eigenvalue cannot become positive. Suppose $q_2^{\lambda_i}(t^*) > 0$ for some $t^* > 0$, where $q_1^{\lambda_i}(0) = r_{\lambda_i}$ and $q_2^{\lambda_i}(0) = 0$. All non-zero eigenvalues being positive integers, this forces $q_1^{\lambda_i}(t^*) \geq 1$ and $q_2^{\lambda_i}(t^*) \geq 1$. By continuity there is then $t' \in [0, t^*]$ with $0 < q_2^{\lambda_i}(t') < 1$, contradicting integrality. The assumption therefore fails and $q_2^{\lambda_i}(t) = 0$ for $\forall t$ during charging, and likewise $q_j^{\lambda_i}(t) = 0$ for all $j \geq 2$. Hence

$$\Pi^{\alpha}_{\lambda_i}(t) = r_{\lambda_i}\, |\lambda_i^\alpha(t)\rangle\langle \lambda_i^\alpha(t)|, \tag{31}$$

so each local reduction of a non-zero spectrum block is rank one at all charging times.

It remains to show that the rank-one projections belonging to different blocks coincide. Take two distinct non-zero eigenvalues $\lambda_i$ and $\lambda_j$. Since $\Pi_{\lambda_i}(t)$ and $\Pi_{\lambda_j}(t)$ are diagonal in the same common product basis, their partial traces are diagonal under the same basis in the space of the $\alpha-$th cell, and two rank-one diagonal projections are either identical or orthogonal. Therefore

$$f(t) = \frac{\mathrm{Tr}\left[\Pi^{\alpha}_{\lambda_i}(t)\Pi^{\alpha}_{\lambda_j}(t)\right]}{r_{\lambda_i} r_{\lambda_j}} = \left| \langle \lambda_i^\alpha(t) | \lambda_j^\alpha(t) \rangle \right|^2 \in \{0, 1\}. \tag{32}$$

The rank-one projections $\Pi^{\alpha}_{\lambda_i}(t)$ vary continuously with $t$, and hence so does $f(t)$. At $t = 0$ both projections coincide with $|E_0^\alpha\rangle\langle E_0^\alpha|$, so $f(0) = 1$. Since $f$ takes only the values 0 and 1 and is continuous, $f(t) = 1$. Thus

$$|\lambda_i^\alpha(t)\rangle \langle \lambda_i^\alpha(t)| = |\lambda_j^\alpha(t)\rangle \left\langle \lambda_j^\alpha(t) \right| \tag{33}$$

for all $\lambda_i, \lambda_j > 0$. Eq. (33) shows that $\Pi^{\alpha}_{\lambda_i}$ is independent of the eigenvalue $\lambda_i$. We therefore relabel it using solely the cell index $\alpha$, writing

$$\Pi^{\alpha}_{\lambda_i}(t) = r_{\lambda_i}\, |\Psi_b^\alpha(t)\rangle\langle \Psi_b^\alpha(t)|. \tag{34}$$

It is not difficult to observe that

$$\text{Tr}\big[(\mathbb{I}_\alpha - |\Psi_b^\alpha(t)\rangle\langle\Psi_b^\alpha(t)|)\, \Pi_{\lambda_i}^\alpha(t)\big] = 0, \tag{35}$$

which by the definition of the partial trace reads

$$\text{Tr}\Big[\overline{\Pi}^\alpha(t)\Pi_{\lambda_i}(t)\Big] = \text{Tr}\left[\overline{\Pi}^\alpha(t)\right]^2 [\Pi_{\lambda_i}(t)]^2 = \left\|\overline{\Pi}^\alpha(t)\Pi_{\lambda_i}(t)\right\|_2^2 = 0 \tag{36}$$

with $\overline{\Pi}^\alpha(t) = (\mathbb{I}_\alpha - |\Psi_b^\alpha(t)\rangle\langle\Psi_b^\alpha(t)|) \otimes \mathbb{I}_{\bar{\alpha}}$. Hence $\overline{\Pi}^\alpha(t)\Pi_{\lambda_i}(t) = 0$, and Eq. (36) forces that the support of $\Pi_{\lambda_i}(t)$ lies in the kernel of $\overline{\Pi}^\alpha$ operator

$$\text{supp}\Pi_{\lambda_i}(t) \subseteq \ker \overline{\Pi}^\alpha(t) = \text{Ran}|\Psi_b^\alpha(t)\rangle\langle\Psi_b^\alpha(t)| \otimes \mathcal{H}_{\bar{\alpha}}. \tag{37}$$

This holds simultaneously for every $\alpha$, hence

$$\text{supp}\Pi_{\lambda_i}(t) \subseteq \bigcap_{\alpha=1}^n \ker \overline{\Pi}^\alpha(t) = (\otimes_{\alpha=1}^n \text{Ran}|\Psi_b^\alpha(t)\rangle\langle\Psi_b^\alpha(t)|) \otimes \mathcal{H}_c. \tag{38}$$

Since the battery support is one dimensional in each cell, the projection $\Pi_{\lambda_i}(t)$, restricted to this support, factorizes as

$$\Pi_{\lambda_i}(t) = (\otimes_{\alpha=1}^n |\Psi_b^\alpha(t)\rangle \langle\Psi_b^\alpha(t)|) \otimes \Pi_{\lambda_i}^c(t), \tag{39}$$

where $\Pi_{\lambda_i}^c(t)$ is an orthogonal projection on the charger. Summing over the non-zero spectrum, $\rho_{bc}(t) = \sum_{\lambda_i>0} \lambda_i \Pi_{\lambda_i}(t)$ yields

$$\rho_{bc}(t) = [\otimes_{\alpha=1}^n |\Psi_b^\alpha(t)\rangle\langle\Psi_b^\alpha(t)|] \otimes \rho^c(t), \tag{40}$$

with $\rho^c(t) = \text{Tr}_b \rho_{bc}(t)$. This factorized form holds for every $t$. $\square$

**Lemma 2.-** For a fixed constant $C \in \mathbb{R}$, the function $h(x_1)+h(x_2)$, with $h(x) = \arcsin\sqrt{x}$, subject to $0 \leq x_1, x_2 \leq 1$ and $x_1 + x_2 = C$ is minimized by the concentrated allocation $(x_1, x_2) = (C, 0)$ or $(x_1, x_2) = (0, C)$ for $C \in [0, 1)$, and by the uniform allocation $(x_1, x_2) = (C/2, C/2)$ for $C \in (1, 2]$. In particular, for $C = 1$, $h(x_1) + h(x_2) = \pi/2$ for any admissible pair $(x_1, x_2)$.

**Proof.-** Consider $f(x) = h(x) + h(C - x)$ with $f'(x) = h'(x) - h'(C - x)$, Since $h'(x)$ is symmetric about $x = 1/2$, the equation $h'(x) = h'(C - x)$ admits either $x = C - x$ or $x + C - x = 1$. Hence for $C \neq 1$ the unique solution for $f'(x) = 0$ is $x = C/2$. While for $C = 1$, the function $f$ is the constant, $f(x) = \pi/2$.

We first consider the case of $C \in [0, 1)$, for which the domain of $f(x)$ is $x \in [0, C]$, and the stationary point $x = C/2 < 1/2$ lies inside the domain. For $0 < x \leq C/2$, we have $x \leq C - x$, and we distinguish two subcases: (a) $C - x < 1/2$ and (b) $C - x > 1/2$. For the subcase (a), $x, C - x \in (0, 1/2)$, where $h'(x)$ is strictly decreasing, so $x < C - x$ implies $h'(x) > h'(C - x)$, i.e., $f'(x) > 0$. For the subcase (b), we have $1 - C + x < 1/2$, and $C < 1$ equals $1 - C + x > x$, thus $x < 1 - C + x < 1/2$. The strict decrease of $h'$ in the interval $x \in [0, 1/2)$ yields $h'(x) > h'(1 - C + x)$. By the symmetry $h'(C - x) = h'(1 - (C - x)) = h'(1 - C + x)$, we obtain $h'(x) > h'(C - x)$, and therefore $f'(x) > 0$. Hence $f(x)$ strictly increases on $x \in (0, C/2)$ for $C \in [0, 1)$. For $C/2 < x < C$, let $y = C - x \in (0, C/2)$, we have $f'(x) = h'(x) - h'(C - x) = h'(C - y) - h'(y) = -f'(y) \leq 0$, hence $f(x)$ monotonically decreases on $x \in (C/2, C)$. Therefore, $x = C/2$ is the global maximum, and the minimum is attained at the end point $x = 0$ or $x = C$, $f_{\min} = f(0) = f(C) = h(0) + h(C) = h(C)$.

We next consider the case of $C \in (1, 2]$, for which the domain is $x \in [C - 1, 1]$, and the stationary point $x = C/2$ lies inside the domain. For $C - 1 < x < C/2$ we have $x < C - x$, and we distinguish two subcases: (c) $x \geq 1/2$ and (d) $x < 1/2$. For the subcase (c), $x, C - x \in [1/2, 1)$, where $h'$ is strictly increasing, so $x < C - x$ gives $f'(x) = h'(x) - h'(C - x) < 0$. As for the subcase (d), since $C > 1$ we have $1 - x < C - x$, and $x < 1/2$ implies $C - x > C - 1 \geq 1/2$, together with $C - x \leq 1$, which yields $1/2 < 1 - x \leq C - x < 1$. The increase of $h'(x)$ on $x \in [1/2, 1]$ then gives $h'(1 - x) \leq h'(C - x)$, and the symmetry $h'(1 - x) = h'(x)$ yields $f'(x) = h'(x) - h'(C - x) \leq 0$. Thus $f(x)$ decreases on $x \in (C - 1, C/2)$ for $C \in (1, 2]$. For the case of $C/2 < x < 1$, let $y = C - x \in (C - 1, C/2)$, we have $f'(x) = h'(x) - h'(C - x) = h'(C - y) - h'(y) = -f'(y) \geq 0$, so $f(x)$ increases on $(C/2, 1)$. Hence $x = C/2$ is the global minimum, with $f_{\min} = f(C/2) = 2h(C/2)$, corresponding to the uniform allocation. Finally, for the case of $C = 1$, the equality is always satisfied: $f(x) = \pi/2$. $\square$

# II. DERIVATION OF THE MAXIMUM CHARGING POWER FOR DIFFERENT CHARGING PROTOCOLS

In this section, we derive all the charging power bounds presented in the main text. The main result of this work is the framework for evaluating the power gain beyond no quantum charging (NQC) protocols that can be achieved through quantum operation, under the constraints (i) and (ii). Before presenting the main results, we first declare the NQC protocols refer to directly or mediately charge a battery in the ground state to obtain non-zero extractable work, without generating quantum correlations among the cells and between the battery and the charger, during charging process. Subsequently, we first provide the charging power limit under the NQC protocol.

## A. Charging power limit for the protocol without quantum correlation

Under the NQC protocols, the battery-charger system remains in a product state

$$\rho_{bc}(t) = \left[\otimes_{\alpha=1}^{n} |\Psi_b^{\alpha}(t)\rangle \langle\Psi_b^{\alpha}(t)|\right] \otimes \rho_c(t) \tag{41}$$

during charging. This fact may not be obvious without the Lemma 1 given in the setup section. However, the NQC bound can be derived with a more general state as

$$\rho_{bc}(t) = \sum_j q_j \left[\otimes_{\alpha=1}^{n} \left|\Psi_b^{\alpha,j}(t)\right\rangle \left\langle\Psi_b^{\alpha,j}(t)\right|\right] \otimes \rho_c^j(t) = \sum_j q_j \rho_{bc}^j(t), \tag{42}$$

where $q_j \geq 0$ are time-independent probabilities satisfying $\sum_j q_j = 1$. Each branch $\rho_{bc}^j(t)$ evolves under the same total Hamiltonian $H_{\text{tot}}(t)$, namely,

$$\rho_{bc}^j(t) = U_{bc}(t)\rho_{bc}^j(0)U_{bc}^{\dagger}(t), \tag{43}$$

with$\rho_{bc}^j(0) = |E_0\rangle\langle E_0| \otimes \rho_c^j(0)$. The initial charger state can be decomposed as $\rho_c(0) = \sum_j q_j \rho_c^j(0)$. Throughout the charging process, each branch is assumed to retain the product structure between the battery and the charger, with the battery state remaining a product state across its cells. As a consequence, the battery state is generally mixed $\rho_b(t) = \sum_j q_j \left|\Psi_b^j(t)\right\rangle \left\langle\Psi_b^j(t)\right|$ with $\left|\Psi_b^j(t)\right\rangle = \otimes_{\alpha=1}^{n} \left|\Psi_b^{\alpha,j}(t)\right\rangle$. Then the charging power bound of the NQC protocols is given as the following Theorem.

**Theorem 1 (NQC bound).-** The charging power of any NQC protocol under the above constraints (i) and (ii) is upper bounded by

$$P_{nqc}(t) \leq P_{\max}^{nqc} = \frac{V_{\max} W(t)}{\sqrt{n} \arcsin \sqrt{W(t)/W_{\max}}}, \tag{44}$$

where $W(t)$ is the transient ergotropy. The maximum power can be achieved by the local charging Hamiltonian

$$V = \frac{V_{\max}}{\sqrt{n}} \sum_{\alpha=1}^{n} \left(\sigma_y^{\alpha} \cos W_{\max}^{\alpha} t + \sigma_x^{\alpha} \sin W_{\max}^{\alpha} t\right) \tag{45}$$

for $\alpha = 1, 2, ..., n$, where $\sigma_{x,y,z}^{\alpha}$ are the Pauli operator in the two-level subspace spanned by $|E_0^{\alpha}\rangle$ and $|E_{\max}^{\alpha}\rangle$ with $E_0^{\alpha}$ and $E_{\max}^{\alpha}$ denoting the corresponding energies, and $W_{\max}^{\alpha} = E_{\max}^{\alpha} - E_0^{\alpha}$.

**Proof.-** Assuming that during charging process, the evolution state has the form of Eq. (42), which includes the NQC case described by Eq. (41). Since the ergotropy is a convex functional of the quantum state [1], the ergotropy of a mixed state is upper bounded by the average ergotropy of its pure-state components,

$$\begin{aligned} W\left[\rho_b(t)\right] \leq & \sum_j q_j W\left[\left|\Psi_b^j(t)\right\rangle\right] = \sum_j q_j \left[\left\langle\Psi_b^j(t)\right| H_b \left|\Psi_b^j(t)\right\rangle - E_0\right] \\ = & \sum_j q_j \sum_{\alpha=1}^{n} \left[\left\langle\Psi_b^{\alpha,j}(t)\right| H_b^{\alpha} \left|\Psi_b^{\alpha,j}(t)\right\rangle - E_0^{\alpha}\right] = \sum_{\alpha=1}^{n} \left[\text{Tr}\rho_b^{\alpha}(t) H_b^{\alpha} - E_0^{\alpha}\right], \end{aligned} \tag{46}$$

where $\rho_b^{\alpha}(t) = \sum_j q_j \left|\Psi_b^{\alpha,j}(t)\right\rangle \left\langle\Psi_b^{\alpha,j}(t)\right|$ is the reduced state of the $\alpha-$th cell.

On the other hand, under the constraint (i) in Eq. (7), we have

$$\mathrm{Tr}\rho_b^\alpha(t)\left[H_b^\alpha - \mathbb{I}_b^\alpha E_0^\alpha\right] = \sum_{j\geq 1}\left(E_j^\alpha - E_0^\alpha\right)p_j^\alpha(t) \leq \left(E_{\max}^\alpha - E_0^\alpha\right)\left[1 - p_0^\alpha(t)\right], \tag{47}$$

with

$$\begin{aligned}
p_0^\alpha(t) =& \langle E_0^\alpha|\, \rho_b^\alpha(t)\, |E_0^\alpha\rangle = \sum_j q_j \left|\langle E_0^\alpha|\Psi_b^{\alpha,j}(t)\rangle\right|^2 = \sum_j q_j \cos^2 D\left[\left|E_0^\alpha\right\rangle, \left|\Psi_b^{\alpha,j}(t)\right\rangle\right] \\
=& \sum_j q_j \left(1 - \sin^2 D\left[\left|E_0^\alpha\right\rangle, \left|\Psi_b^{\alpha,j}(t)\right\rangle\right]\right) = 1 - \sum_j q_j \sin^2 D\left[\left|E_0^\alpha\right\rangle, \left|\Psi_b^{\alpha,j}(t)\right\rangle\right]
\end{aligned} \tag{48}$$

the ground-state population of the $\alpha-$th cell, where $D(\rho,\sigma) = \arccos\sqrt{F(\rho,\sigma)}$ is the Bures distance of density matrices, which is a function related to the fidelity $F(\rho,\sigma) = \left(\mathrm{Tr}\sqrt{\sqrt{\rho}\sigma\sqrt{\rho}}\right)^2$.

Substituting Eq. (48) into Eq. (47), we have

$$\mathrm{Tr}\rho_b^\alpha(t)H_b^\alpha - E_0^\alpha \leq W_{\max}^\alpha \sum_j q_j \sin^2 D\left[\left|E_0^\alpha\right\rangle, \left|\Psi_b^{\alpha,j}(t)\right\rangle\right] \tag{49}$$

Let $g(x) = \left(\arcsin\sqrt{x}\right)^2$, which is increasing

$$g'(x) = \frac{\arcsin\sqrt{x}}{\sqrt{x(1-x)}} > 0 \tag{50}$$

and convex

$$g''(x) = \frac{\sqrt{x(1-x)} + (2x-1)\arcsin\sqrt{x}}{2\left[x(1-x)\right]^{3/2}} > 0 \tag{51}$$

within the interval $x \in (0,1)$, satisfying the Jensen's inequality $ng\left(\frac{1}{n}\sum_j x_j\right) \leq \sum_j g(x_j)$. From Eq. (46), an upper bound of the ergotropy can be given by

$$ng\left(\frac{W(t)}{W_{\max}}\right) \leq ng\left(\sum_{\alpha=1}^n \frac{\mathrm{Tr}\rho_b^\alpha(t)H_b^\alpha - E_0^\alpha}{nW_{\max}^\beta}\right) \leq \sum_{\alpha=1}^n g\left(\frac{\mathrm{Tr}\rho_b^\alpha(t)H_b^\alpha - E_0^\alpha}{W_{\max}^\alpha}\right), \tag{52}$$

where the first and final inequalities are obtained by using increasing property and the Jensen's inequality of $g(x)$, respectively. Besides, the monotonically increasing property of $g(x)$ yields

$$g\left(\frac{\mathrm{Tr}\rho_b^\alpha(t)H_b^\alpha - E_0^\alpha}{W_{\max}^\alpha}\right) \leq g\left(\sum_j q_j \sin^2 D\left[\left|E_0^\alpha\right\rangle, \left|\Psi_b^{\alpha,j}(t)\right\rangle\right]\right), \tag{53}$$

according to the inequality Eq. (49). We further apply the generalized Jensen's inequality $g\left(\sum_j q_j x_j\right) \leq \sum_j q_j g(x_j)$ and obtain

$$g\left(\sum_j q_j \sin^2 D\left[\left|E_0^\alpha\right\rangle, \left|\Psi_b^{\alpha,j}(t)\right\rangle\right]\right) \leq \sum_j q_j g\left(\sin^2 D\left[\left|E_0^\alpha\right\rangle, \left|\Psi_b^{\alpha,j}(t)\right\rangle\right]\right) = \sum_j q_j D^2\left[\left|E_0^\alpha\right\rangle, \left|\Psi_b^{\alpha,j}(t)\right\rangle\right]. \tag{54}$$

For each pure state $\left|\Psi_b^{\alpha,j}(t)\right\rangle$ undergoing unitary evolution from $|E_0^\alpha\rangle$, the Bures angle, as the geodesics distance, is bounded by the length of the evolution trajectory,

$$\begin{aligned}
D\left[\left|E_0^\alpha\right\rangle, \left|\Psi_b^{\alpha,j}(t)\right\rangle\right] &= D\left[e^{iH_bt}\left|E_0^\alpha\right\rangle, e^{iH_bt}\left|\Psi_b^{\alpha,j}(t)\right\rangle\right] = D\left[\left|\tilde{E}_0^\alpha\right\rangle, \left|\tilde{\Psi}_b^{\alpha,j}(t)\right\rangle\right] \\
&\leq \frac{1}{2}\int_0^t ds\sqrt{\mathcal{F}\left[\tilde{\rho}_b^{\alpha,j}(s), \frac{d}{dt}\tilde{\rho}_b^{\alpha,j}(s)\right]} \leq \frac{1}{2}\sqrt{t}\left(\int_0^t ds\mathcal{F}\left[\tilde{\rho}_b^{\alpha,j}(s), \frac{d}{dt}\tilde{\rho}_b^{\alpha,j}(s)\right]\right)^{\frac{1}{2}},
\end{aligned} \tag{55}$$

where the final inequality is obtained by using the Cauchy-Schwartz inequality, and the superscript tilde denotes the operator in the interaction picture $\tilde{X} = e^{i(H_b+H_c)t} X e^{-i(H_b+H_c)t}$. Combining Eqs. (52,53,54,55), we have

$$ng\left(\frac{W(t)}{W_{\max}}\right) \leq \frac{t}{4}\int_0^t ds \sum_j q_j \sum_{\alpha=1}^{n} \mathcal{F}\left[\tilde{\rho}_b^{\alpha,j}(s), \frac{d}{dt}\tilde{\rho}_b^{\alpha,j}(s)\right]. \tag{56}$$

Since

$$\tilde{\rho}_b^j(t) \equiv e^{iH_bt}\rho_b^j(t)e^{-iH_bt} = \otimes_{\alpha=1}^n e^{iH_b^\alpha t}\rho_b^{\alpha,j}(t)e^{-iH_b^\alpha t} \equiv \otimes_{\alpha=1}^n \tilde{\rho}_b^{\alpha,j} \tag{57}$$

exhibits a product state form, the QFI of each cell is additive $\mathcal{F}\left[\otimes_{\alpha=1}^n \rho^\alpha(t), \otimes_{\alpha=1}^n \dot{\rho}^\alpha(t)\right] = \sum_{\alpha=1}^n \mathcal{F}\left[\rho^\alpha(t), \dot{\rho}^\alpha(t)\right]$ [2], we have

$$\begin{aligned}
\sum_j q_j \sum_{\alpha=1}^n \mathcal{F}\left[\tilde{\rho}_b^{\alpha,j}(t), \frac{d}{dt}\tilde{\rho}_b^{\alpha,j}(t)\right] = \sum_j q_j \mathcal{F}\left[\tilde{\rho}_b^j(t), \frac{d}{dt}\tilde{\rho}_b^j(t)\right] &\leq \sum_j q_j \mathcal{F}\left[\tilde{\rho}_{bc}^j(t), \frac{d}{dt}\tilde{\rho}_{bc}^j(t)\right] \\
&\leq 4\sum_j q_j \left(\Delta\tilde{V}\left[\tilde{\rho}_{bc}^j(t)\right]\right)^2 = 4\sum_j q_j \left(\Delta V\left[\rho_{bc}^j(t)\right]\right)^2,
\end{aligned} \tag{58}$$

where the inequality follows from the contractivity of the QFI under partial trace, and the equalities in the second line hold because the QFI is upper bounded by the energy fluctuation [3] and its invariance under unitary transformation.

Note that the right-hand side of Eq. (58) is the average energy fluctuation, which is bounded by $V_{\max}$ under the constraint $\Delta V\left[\rho_{bc}\right] \leq V_{\max}$, because

$$\begin{aligned}
\left(\Delta V\left[\rho_{bc}\right]\right)^2 &= \mathrm{Tr}\left(\sum_j q_j \rho_{bc}^j V^2\right) - \left(\mathrm{Tr}\left(\sum_j q_j \rho_{bc}^j\right)V\right)^2 = \sum_j q_j \mathrm{Tr}\rho_{bc}^j V^2 - \left(\sum_j q_j \mathrm{Tr}\rho_{bc}^j V\right)^2 \\
&= \sum_j q_j \mathrm{Tr}\rho_{bc}^j V^2 - \sum_j q_j \left(\mathrm{Tr}\rho_{bc}^j V\right)^2 + \sum_j q_j \left(\mathrm{Tr}\rho_{bc}^j V\right)^2 - \left(\sum_j q_j \mathrm{Tr}\rho_{bc}^j V\right)^2 \\
&= \sum_j q_j \left(\mathrm{Tr}\rho_{bc}^j V^2 - \left(\mathrm{Tr}\rho_{bc}^j V\right)^2\right) + \sum_j q_j \left(\mathrm{Tr}\rho_{bc}^j V\right)^2 - \left(\sum_j q_j \mathrm{Tr}\rho_{bc}^j V\right)^2 \\
&= \sum_j q_j \left(\Delta V\left[\rho_{bc}^j\right]\right)^2 + \left(\Delta V^{\mathrm{C}}\right)^2 \leq V_{\max}^2,
\end{aligned} \tag{59}$$

where

$$\Delta V^{\mathrm{C}} = \sqrt{\sum_j q_j \left(\mathrm{Tr}\rho_{bc}^j V\right)^2 - \left(\sum_j q_j \mathrm{Tr}\rho_{bc}^j V\right)^2} \geq 0 \tag{60}$$

is the classical portion of fluctuation of the charging Hamiltonian. The final line in Eq. (59) yields

$$\sum_j q_j \left(\Delta V\left[\rho_{bc}^j\right]\right)^2 \leq \left(\Delta V\left[\rho_{bc}\right]\right)^2 \leq V_{\max}^2 \tag{61}$$

due to the non-negativity of $\left(\Delta V^C\right)^2$. Combining Eq. (56,58,61), we have

$$n\left[\arcsin\sqrt{\frac{W(t)}{W_{\max}}}\right]^2 \leq V_{\max}^2 t^2, \tag{62}$$

which is the bound in Eq. (44).

To show the attainability of the bound in Eq. (44), we construct the optimal NQC Hamiltonian $V_{nqc} = \sum_{\alpha=1}^{n} V_{nqc}^{\alpha}$ with

$$V_{nqc}^{\alpha}(t) = \frac{V_{\max}}{\sqrt{n}} \left( \sigma_y^{\alpha} \cos W_{\max}^{\alpha} t + \sigma_x^{\alpha} \sin W_{\max}^{\alpha} t \right), \tag{63}$$

where $W_{\max}^{\alpha} = E_{\max}^{\alpha} - E_0^{\alpha}$ is the resonant frequency, and $\sigma_{x,y,z}^{\alpha}$ denote the Pauli operators within the two-level subspace spanned by $\{|E_0^{\alpha}\rangle, |E_{\max}^{\alpha}\rangle\}$, the maximum excited state $|E_{\max}^{\alpha}\rangle$ satisfies $\langle E_{\max}^{\alpha}|H_b^{\alpha}|E_{\max}^{\alpha}\rangle = E_{\max}^{\alpha}$ and $\langle E_0^{\alpha}|E_{\max}^{\alpha}\rangle = 0$, which need not be an eigenstate of $H_b^{\alpha}$. The evolution trajectory of each cell is completely confined to the two-level subspace, we therefore project the total Hamiltonian onto the evolution subspace, and obtain the effective Hamiltonian as

$$H_{\text{tot}} = \begin{pmatrix} E_0^{\alpha} & -i\frac{V_{\max}}{\sqrt{n}} e^{iW_{\max}^{\alpha} t} \\ i\frac{V_{\max}}{\sqrt{n}} e^{-iW_{\max}^{\alpha} t} & E_{\max}^{\alpha} \end{pmatrix}. \tag{64}$$

To obtain the form of the evolution operator, we first transform to the interaction picture, in which the charging Hamiltonian takes the form

$$\begin{aligned} \tilde{V}_{nqc}^{\alpha} = e^{iH_b^{\alpha} t} V(t) e^{-iH_b t} &= \begin{pmatrix} e^{iE_0^{\alpha} t} & 0 \\ 0 & e^{iE_{\max}^{\alpha} t} \end{pmatrix} \begin{pmatrix} 0 & -i\frac{V_{\max}}{\sqrt{n}} e^{iW_{\max}^{\alpha} t} \\ i\frac{V_{\max}}{\sqrt{n}} e^{-iW_{\max}^{\alpha} t} & 0 \end{pmatrix} \begin{pmatrix} e^{-iE_0^{\alpha} t} & 0 \\ 0 & e^{-iE_{\max}^{\alpha} t} \end{pmatrix} \\ &= \begin{pmatrix} 0 & -i\frac{V_{\max}}{\sqrt{n}} e^{i(W_{\max}^{\alpha} + E_0^{\alpha})t} \\ i\frac{V_{\max}}{\sqrt{n}} e^{-i(W_{\max}^{\alpha} - E_{\max}^{\alpha})t} & 0 \end{pmatrix} \begin{pmatrix} e^{-iE_0^{\alpha} t} & 0 \\ 0 & e^{-iE_{\max}^{\alpha} t} \end{pmatrix} \\ &= \begin{pmatrix} 0 & -i\frac{V_{\max}}{\sqrt{n}} e^{i(W_{\max}^{\alpha} + E_0^{\alpha} - E_{\max}^{\alpha})t} \\ i\frac{V_{\max}}{\sqrt{n}} e^{-i(W_{\max}^{\alpha} - E_{\max}^{\alpha} + E_0^{\alpha})t} & 0 \end{pmatrix} = \frac{V_{\max}}{\sqrt{n}} \begin{pmatrix} 0 & -i \\ i & 0 \end{pmatrix}, \end{aligned} \tag{65}$$

which is the time-independent Pauli operator, the corresponding evolution operator reads

$$e^{-i\tilde{V}_{nqc}^{\alpha} t} = \begin{pmatrix} \cos \frac{V_{\max}}{\sqrt{n}} t & -\sin \frac{V_{\max}}{\sqrt{n}} t \\ \sin \frac{V_{\max}}{\sqrt{n}} t & \cos \frac{V_{\max}}{\sqrt{n}} t \end{pmatrix}. \tag{66}$$

Then the resulting state in the Schrödinger picture takes the form

$$|\Psi_b^{\alpha}(t)\rangle = e^{-iH_b^{\alpha} t} e^{-i\tilde{V}_{nqc}^{\alpha} t} |E_0^{\alpha}\rangle = e^{-iE_0 t} \cos \frac{V_{\max}}{\sqrt{n}} t \, |E_0^{\alpha}\rangle + e^{-iH_b^{\alpha} t} \sin \frac{V_{\max}}{\sqrt{n}} t \, |E_{\max}^{\alpha}\rangle. \tag{67}$$

As a result, the ergotropy of the battery is

$$\begin{aligned} W(t) = \sum_{\alpha=1}^{n} W^{\alpha}(t) = & \sum_{\alpha=1}^{n} \left[ E_0^{\alpha} \left( \cos^2 \frac{V_{\max}}{\sqrt{n}} t - 1 \right) + E_{\max}^{\alpha} \sin^2 \frac{V_{\max}}{\sqrt{n}} t \right] \\ = & n(E_{\max}^{\alpha} - E_0^{\alpha}) \sin^2 \frac{V_{\max}}{\sqrt{n}} t = W_{\max} \sin^2 \frac{V_{\max}}{\sqrt{n}} t. \end{aligned} \tag{68}$$

Solving for the charging time gives

$$t = \frac{\sqrt{n} \arcsin \sqrt{W(t)/W_{\max}}}{V_{\max}}, \tag{69}$$

and the charging power can be immediately calculated as

$$P(t) = \frac{V_{\max} W(t)}{\sqrt{n} \arcsin \sqrt{W(t)/W_{\max}}} = P_{\max}^{nqc}, \tag{70}$$

which coincides with the upper bound of charging power in Eq. (44), we call the charging protocol saturating the bound Eq. (44) the optimal NQC protocol. $\square$

Theorem 1 gives the attainable charging power limit for the NQC protocol. It applies to protocols of the form in Eq. (42), and hence also covers the NQC bound (41). Any charging protocol that exceeds the NQC bound must generate quantum correlations during charging process, but the converse does not generally hold. Quantum correlations need

not yield any gain in charging power. For instance, the NQC bound applies to protocols following Eq. (42), which can be seen as the result of combining NQC protocols through classical channels. The state in Eq. (42) can exhibit non-zero quantum discord, since its branches are not required to be mutually orthogonal. Nevertheless, this discord does not produce charging power beyond the NQC bound.

To quantify the advantage of the charging power brought by quantum correlation, we provide the following definition.

**Definition 1.**-The quantum advantage of a charging protocol with the expected ergotropy $W(t)$ at time $t$ can be measured by the extent to which the ratio $\Gamma$ of its charging power $P(t)$ and the NQC bound exceeds 1 with

$$\Gamma = \frac{P(t)}{P_{\max}^{nqc}} = \frac{\sqrt{n}\arcsin\sqrt{W(t)/W_{\max}}}{V_{\max}t}. \tag{71}$$

Definition 1 indicates that $\Gamma > 1$ yields the quantum advantage. For some specific QBs, the charging time $t$ uniquely determines the ergotropy of the battery, hence $\Gamma$ is merely a function of the ergotropy $W(t)$ of the battery. With this definition, one can further study the quantum advantage of various charging protocols.

## B. The charging power limit for classical battery

In previous studies, the quantum advantage usually referred to the charging power gain that can be obtained through quantum entanglement, without emphasizing the quantum features that distinguish it from classical systems, except for studies in Refs. [4, 5] by Andolina et al. In this subsection, we show that the NQC bound of QBs can be fully reproduced by their classical counterparts. However, there are usually two different perspectives to generalize the interaction energy fluctuation to the classical case. One is the bound on the orbit velocity, and the other is the bound on the Hamiltonian flow velocity. The first generalization corresponds to case of the deterministic trajectory in the phase space, which is a special case of the second generalization that corresponds to the ensemble understanding. We now begin with the perspective of the orbit velocity.

**Theorem 2**.- Given a quantum system governed by the Hamiltonian $H_{\text{tot}}(t) = H_{\text{sys}} + V(t)$, where $H_{\text{sys}}$ is the free Hamiltonian and $V(t)$ is the interaction Hamiltonian. The interaction-energy fluctuation in the interaction picture reads

$$\Delta V(t) = \sqrt{\text{Tr}\left[\rho_I(t)V_I^2(t)\right] - \left(\text{Tr}\left[\rho_I(t)V_I(t)\right]\right)^2}. \tag{72}$$

Then, the Bures geometric speed of the quantum state satisfies

$$v_{\text{B}}(t) \leq \Delta V(t). \tag{73}$$

For pure states, the inequality becomes an equality.

**Proof.-** According to Refs. [6, 7], we have the infinitesimal Bures distance as

$$ds_B^2 = \frac{1}{2}\sum_{k,l}\frac{|\dot{\rho}_{kl}|^2}{p_k + p_l}dt^2 = \frac{1}{4}\mathcal{F}^2dt^2, \tag{74}$$

where the eigen-decomposition $\rho = \sum_k p_k \left|k\right\rangle\left\langle k\right|$ is considered, and $\mathcal{F}$ is the quantum Fisher information (QFI) [8, 9]. Thus the Bures geometric speed can be given by

$$v_{\text{B}}(t) = \frac{1}{2}\sqrt{\mathcal{F}(t)}. \tag{75}$$

Considering the von Neumann equation,

$$\dot{\rho}_I(t) = -i[V_I(t), \rho_I(t)], \tag{76}$$

we have

$$\dot{\rho}_I(t)_{kl} = -i(p_l - p_k)\left\langle k\right|V_I(t)\left|l\right\rangle. \tag{77}$$

Substituting Eq. (77) into the QFI yields

$$\begin{aligned}
\mathcal{F}(t) &= 2\sum_{i,j}\frac{(p_i - p_j)^2}{p_i + p_j}|V_{ij}(t)|^2 \\
&\leq 2\sum_{i,j}(p_i + p_j)|V_{ij}(t)|^2,
\end{aligned} \tag{78}$$

where the inequality comes from

$$\frac{(p_i - p_j)^2}{p_i + p_j} \le p_i + p_j. \tag{79}$$

Replacing the interaction Hamiltonian $V(t)$ by

$$\overline{V}_I(t) = V_I(t) - \langle V_I(t) \rangle I, \tag{80}$$

one directly obtains

$$\begin{aligned}
\mathcal{F}(t) &\le 2 \sum_{i,j} (p_i + p_j) |\overline{V}_{ij}(t)|^2 \\
&= 2 \sum_{i,j} (p_i \langle i| \overline{V}(t) |j\rangle \langle j| \overline{V}(t) |i\rangle + p_j \langle i| \overline{V}(t) |j\rangle \langle j| \overline{V}(t) |i\rangle) \\
&= 4 \operatorname{Tr} \left[ \rho_I(t) \overline{V}_I^2(t) \right] = 4 \big( \Delta V(t) \big)^2,
\end{aligned} \tag{81}$$

which verifies the upper bound.

For a pure state $\rho_I(t) = |\psi_I(t)\rangle \langle \psi_I(t)|$, the Bures metric reduces to the Fubini–Study metric [10–12]. Based on the Fubini–Study speed

$$v_{\mathrm{FS}} = \sqrt{\left\langle \dot{\psi}_I \middle| \dot{\psi}_I \right\rangle - \left| \left\langle \psi_I \middle| \dot{\psi}_I \right\rangle \right|^2}. \tag{82}$$

According to the Schrödinger equation in the interaction picture $i \frac{d|\psi_I\rangle}{dt} = V_I |\psi_I\rangle$, we can immediately find $v_{\mathrm{FS}}^2 = (\Delta V)^2$. The proof is completed. $\square$

Thus the fluctuation of the interaction energy gives an upper bound on the evolution speed of quantum states. This bound generalizes to classical systems in the same spirit. We now construct the classical counterpart of the two-level quantum battery, a classical unit spin evolving on the Bloch sphere. Note that the Fubini Study speed of the classical spin is twice the Bures speed, $v_{\mathrm{FS}} = 2v_{\mathrm{B}}$, so the quantum constraint $\tilde{v}_{\mathrm{B}} \le \Delta V \le V_{\mathrm{max}}$ reads $\tilde{v}_{\mathrm{FS}} \le 2V_{\mathrm{max}}$ for the classical spin, with the tilde marking the interaction picture, in which the intrinsic Hamiltonian is removed from the charging dynamics.

The classical unit spin described by a three-dimensional vector $\mathbf{S}^\alpha(t) = (S_x^\alpha(t), S_y^\alpha(t), S_z^\alpha(t))$ with the normalization $|\mathbf{S}^\alpha(t)| = 1$ and speed limit $v_{\mathrm{FS}} = |\dot{\mathbf{S}}(t)| = \sqrt{\sum_{\alpha=1}^n \left| \dot{\mathbf{S}}^\alpha \right|^2} \le 2V_{\mathrm{max}}$. We identify the north and south poles of the sphere with the uncharged and fully charged states, respectively. The intrinsic Hamiltonian of the classical spin reads

$$H_\alpha^{\mathrm{cl}} = E_0^\alpha + \frac{W_{\mathrm{max}}^\alpha}{2} (1 - S_z^\alpha), \tag{83}$$

where $W_{\mathrm{max}}^\alpha = E_{\mathrm{max}}^\alpha - E_0^\alpha$ with $E_0^\alpha$ and $E_{\mathrm{max}}^\alpha$ denoting the minimum and maximum energies of the cell of the classical battery. Clearly, the minimum energy is attained at $\mathbf{S}_0^\alpha = (0, 0, 1)$ and the maximum energy corresponds to $\mathbf{S}_{\mathrm{max}}^\alpha = (0, 0, -1)$.

To find out the time-optimal charging, we consider an external charging interaction as

$$V_{\mathrm{drive}}^\alpha(t) = -2 \frac{V_{\mathrm{max}}}{\sqrt{n}} \big( \cos \omega_0 t \, S_x^\alpha + \sin \omega_0 t \, S_y^\alpha \big) \tag{84}$$

with $\omega_0 = \frac{1}{2} W_{\mathrm{max}}^\alpha$ and $2V_{\mathrm{max}}/\sqrt{n}$ denoting the constant amplitude of the drive, so the total Hamiltonian is $H_\alpha^{\mathrm{cl}}(t) = -\omega_0 S_z^\alpha + V_{\mathrm{drive}}^\alpha(t)$. Based on the Hamilton's rule [13] $\dot{S}_{x,y,z}^\alpha = \{S_{x,y,z}^\alpha, H_\alpha^{\mathrm{cl}}(t)\}$, we get the equations of motion as

$$\begin{aligned}
\dot{S}_x^\alpha &= \omega_0 S_y^\alpha - 2 \frac{V_{\mathrm{max}}}{\sqrt{n}} \sin \omega_0 t \, S_z^\alpha, \\
\dot{S}_y^\alpha &= -\omega_0 S_x^\alpha + 2 \frac{V_{\mathrm{max}}}{\sqrt{n}} \cos \omega_0 t \, S_z^\alpha, \\
\dot{S}_z^\alpha &= -2 \frac{V_{\mathrm{max}}}{\sqrt{n}} \big( \cos \omega_0 t \, S_y^\alpha - \sin \omega_0 t \, S_x^\alpha \big).
\end{aligned} \tag{85}$$

Considering a rotation about the $z$ axis with angular frequency $\omega_0$, to enter an interaction picture, we arrive at

$$
\begin{aligned}
\dot{\tilde{S}}_x^\alpha &= 0, \\
\dot{\tilde{S}}_y^\alpha &= 2\tfrac{V_{\max}}{\sqrt{n}} \tilde{S}_z^\alpha, \\
\dot{\tilde{S}}_z^\alpha &= -2\tfrac{V_{\max}}{\sqrt{n}} \tilde{S}_y^\alpha.
\end{aligned} \tag{86}
$$

Let the spin be initialized at the north pole

$$
\tilde{S}_x^\alpha(0) = 0, \quad \tilde{S}_y^\alpha(0) = 0, \quad \tilde{S}_z^\alpha(0) = 1, \tag{87}
$$

one can immediately find that

$$
\tilde{S}_x^\alpha = 0, \tilde{S}_y^\alpha = \sin\left(\frac{2V_{\max}}{\sqrt{n}} t\right), \tilde{S}_z^\alpha = \cos\left(\frac{2V_{\max}}{\sqrt{n}} t\right), \tag{88}
$$

which directly implies $\tilde{v}_{\mathrm{FS}} = 2V_{\max}$ satisfying the constraint. Thus we can obtain the instantaneous stored energy

$$
H_\alpha^{\mathrm{cl}}(t) = E_0^\alpha + \omega_0 \left[1 - S_z^\alpha(t)\right] = E_0^\alpha + \omega_0 \left[1 - \cos\left(\frac{2V_{\max}}{\sqrt{n}} t\right)\right], \tag{89}
$$

which gives the classical 'ergotropy' (energy gain) as

$$
W^\alpha(t) = H_\alpha^{\mathrm{cl}}(t) - E_0^\alpha = W_{\max}^\alpha \sin^2\left(\frac{V_{\max} t}{\sqrt{n}}\right). \tag{90}
$$

Solving for the time $t$ yields

$$
t = \frac{\sqrt{n}}{V_{\max}} \arcsin \sqrt{\frac{W(t)}{W_{\max}}}. \tag{91}
$$

Therefore, the average charging power is

$$
P(t) = \frac{W(t)}{t} = \frac{V_{\max} W(t)}{\sqrt{n} \arcsin \sqrt{W(t)/W_{\max}}}. \tag{92}
$$

This is exactly the classical average power for the given ergotropy $W(t)$, and the bound it implies is precisely the NQC bound.

Now, we would like to emphasize that the above $n$-cell classical spin battery also admits a statistical interpretation in terms of the Fisher–Rao geometry [9]. We consider the statistical representation induced by the spin projections along $z$ axis. For each spin, we introduce $p_\pm(t) = \frac{1 \pm S_z^\alpha(t)}{2}$. Based on our classical spin battery, we suppose all spins evolve synchronously along the same trajectory, the joint statistical distribution of the battery can be given by

$$
P(x_1, \ldots, x_n; t) = \prod_{\alpha=1}^{N} p_{x_\alpha}(t), \quad x_\alpha = \pm. \tag{93}
$$

For this factorized statistical model, the Fisher information is additive, and the Fisher–Rao speed of the entire battery is $V_{\mathrm{FR}}^{\mathrm{tot}} = \sqrt{n}\, v_{\mathrm{FR}}^{(1)}$. For the meridian-rotation trajectory considered above, we have $S_z^\alpha(t) = \cos\theta(t)$, which gives $p_\pm(t) = \frac{1 \pm \cos\theta(t)}{2}$. Consider the definition of Fisher information [8] $F(t) = \sum_i p_i(t) \left[\partial_t \ln p_i(t)\right]^2$, we have $F_1(t) = \frac{\dot{p}_+^2}{p_+} + \frac{\dot{p}_-^2}{p_-}$. Thus one can obtain $F_1(t) = \dot{\theta}^2(t)$. Based on the Fisher-Rao metric [9], we have

$$
V_{\mathrm{FR}}^{(1)} = |\dot{\theta}(t)|, \qquad V_{\mathrm{FR}}^{\mathrm{tot}} = \sqrt{n} |\dot{\theta}(t)|. \tag{94}
$$

We now impose the global Fisher–Rao speed constraint $V_{\mathrm{FR}}^{\mathrm{tot}} \leq 2V_{\max}$. The previous synchronized spin-driving protocol provides a concrete realization that saturates this constraint throughout the charging process. So we choose $\dot{\theta}(t) = \frac{2V_{\max}}{\sqrt{n}}$, which leads to the same charging trajectory and stored-energy evolution as in the preceding construction. This demonstrates that the proposed global Fisher–Rao geometric speed constraint of our example is compatible with an explicitly realizable synchronized charging protocol of a many-cell classical spin battery, which achieves the same average charging power as obtained in the preceding trajectory-based construction. We emphasize that this construction serves as an illustrative example of the feasibility of the statistical-geometric formulation, rather than a general statement about arbitrary classical Hamiltonian systems. In other words, we also find a classical charging protocol to realize the NQC bound if we generalize our constraint in the ensemble perspective.

### C. The charging power limit for general charging protocols

In this subsection, we derive the charging power limit for the general charging protocols (GCPs), in which no further restriction on the battery-charger state is imposed during charging. The charging power of any GCP cannot exceed the following bound.

**Theorem 3 (GCP bound).-** For a GCP governed by the total Hamiltonian in Eq. (5), provided that the battery gains an amount of ergotropy $W(t)$, the charging power limit is upper bounded as

$$P(t) \leq P_{\max}(t) = \frac{V_{\max} W(t)}{\arcsin \sqrt{W(t)/W_{\max}}}. \tag{95}$$

Hence the maximal quantum advantage of GCP is given by

$$\Gamma \leq \Gamma_{\max} = \sqrt{n}. \tag{96}$$

**Proof.-** Under the constraint (i) in Eq. (7), the internal energy of the battery is bounded by

$$\begin{aligned}
\mathrm{Tr}\rho_b(t) H_b - E_0 &= \sum_{\alpha=1}^{n} \mathrm{Tr}\rho_b(t) \left[ H_b^{\alpha} - \mathbb{I}_b^{\alpha} E_0^{\alpha} \right] = \sum_{\alpha=1}^{n} \left[ \sum_{j \geq 1} p_j^{\alpha}(t) \left( E_j^{\alpha} - E_0^{\alpha} \right) \right] \\
&\leq \sum_{\alpha=1}^{n} \left( E_{\max}^{\alpha} - E_0^{\alpha} \right) \left( 1 - p_0^{\alpha} \right).
\end{aligned} \tag{97}$$

On the other hand, the passive-state energy is lower bounded by the ground-state energy

$$\mathrm{Tr}\rho_{ps} H_b \geq n E_0^{\alpha} = E_0. \tag{98}$$

Combining Eqs. (97,98), we have

$$\begin{aligned}
W(t) =& \mathrm{Tr}\rho_b(t) H_b - \mathrm{Tr}\rho_{ps} H_b \leq \mathrm{Tr}\rho_b(t) H_b - E_0 \leq \sum_{\alpha=1}^{n} \left( E_{\max}^{\alpha} - E_0^{\alpha} \right) \left( 1 - p_0^{\alpha} \right) \\
=& \left( E_{\max}^{\alpha} - E_0^{\alpha} \right) \left( n - \sum_{\alpha=1}^{n} p_0^{\alpha} \right) = \left( E_{\max} - E_0 \right) \left( 1 - \frac{1}{n} \sum_{\alpha=1}^{n} p_0^{\alpha} \right) \leq \left( E_{\max} - E_0 \right) \left( 1 - p_0 \right)
\end{aligned} \tag{99}$$

with $p_0 = \langle E_0 | \rho_b | E_0 \rangle$ the ground state population of the battery. Note that the ground-state population $p_0 = F\left[\rho_b(0), \rho_b(t)\right]$ is the fidelity between the initial state and the evolving state of the battery. Since $\arccos(x)$ is a strictly monotonically decreasing function, it follows that

$$\arcsin \sqrt{\frac{W(t)}{W_{\max}}} = \arccos \sqrt{1 - \frac{W(t)}{W_{\max}}} \leq D\left[\rho_b(0), \rho_b(t)\right] = \arccos \sqrt{p_0(t)} \tag{100}$$

with $D(\rho, \sigma) = \arccos \sqrt{F(\rho, \sigma)}$ the Bures angle satisfying the contractivity under the partial trace and the triangle inequality $D(\rho, \sigma) \leq D(\rho, \epsilon) + D(\epsilon, \sigma)$ [14, 15]. Following these properties of the Bures angle, we obtain

$$\begin{aligned}
& D\left[\rho_b(0), \rho_b(t)\right] = D\left[ U_b^{\dagger}(t) \rho_b(0) U_b(t), U_b^{\dagger}(t) \rho_b(t) U_b(t) \right] = D\left[ \rho_b(0), U_b^{\dagger}(t) \rho_b(t) U_b(t) \right] \\
=& D\left[ \mathrm{Tr}_c \rho_{bc}(0), U_b^{\dagger}(t) \mathrm{Tr}_c \rho_{bc}(t) U_b(t) \right] = D\left[ \mathrm{Tr}_c \rho_{bc}(0), U_b^{\dagger}(t) \mathrm{Tr}_c \left[ U_c^{\dagger}(t) \rho_{bc}(t) U_c(t) \right] U_b(t) \right] \\
=& D\left[ \mathrm{Tr}_c \tilde{\rho}_{bc}(0), \mathrm{Tr}_c \tilde{\rho}_{bc}(t) \right] \leq D\left[ \tilde{\rho}_{bc}(0), \tilde{\rho}_{bc}(t) \right] \leq \int_0^t ds \sqrt{ \mathcal{F}\left[ \tilde{\rho}_{bc}(s), \frac{d}{dt} \tilde{\rho}_{bc}(s) \right] / 4 } \\
\leq& \int_0^t ds \Delta \tilde{V}\left[ \tilde{\rho}_{bc}(s) \right] = \int_0^t ds \Delta V\left[ \rho_{bc}(s) \right] \leq \int_0^t ds V_{\max} = V_{\max} t,
\end{aligned} \tag{101}$$

where $U_{b(c)}(t) = e^{-iH_{b(c)}t}$, and $\tilde{X} = e^{i(H_b + H_c)tt} X e^{-i(H_b + H_c)t}$ denotes an operator $X$ in the interaction picture. The first and last inequalities in the third line arise from contractivity and triangle inequality of the Bures angle,

respectively. The triangle inequality admits an integral form $D(\rho_0, \rho_t) \leq \int_0^t dl$ with $dl = D(\rho_t, \rho_{t+dt}) = dt\sqrt{\mathcal{F}}/4$ the infinitesimal distance, which relates to the quantum Fisher information [16, 17], and takes a form of [18]

$$
\begin{aligned}
4d\tilde{l}^2 &= \mathcal{F}\left[\tilde{\rho}_{bc}(t), \frac{d}{dt}\tilde{\rho}_{bc}(t)\right] = 2\sum_{j\neq k}\frac{(\lambda_j-\lambda_k)^2}{\lambda_j+\lambda_k}\left|\left\langle\tilde{j}\right|\tilde{V}\left|\tilde{k}\right\rangle\right|^2 \\
&= 2\sum_{j\neq k}\frac{(\lambda_j-\lambda_k)^2}{\lambda_j+\lambda_k}\left|\langle j|\left[V-\mathrm{Tr}\left(\rho_{bc}(t)V\right)\mathbb{I}\right]|k\rangle\right|^2 \\
&\leq 2\sum_{j\neq k}(\lambda_j+\lambda_k)\left|\langle j|\left[V-\mathrm{Tr}\left(\rho_{bc}(t)V\right)\mathbb{I}\right]|k\rangle\right|^2 = 4\sum_{j\neq k}\lambda_j\left|\langle j|\left[V-\mathrm{Tr}\left(\rho_{bc}(t)V\right)\mathbb{I}\right]|k\rangle\right|^2 \\
&= 4\left[\mathrm{Tr}\left(\rho_{bc}(t)\left[V-\mathrm{Tr}\left(\rho_{bc}(t)V\right)\mathbb{I}\right]^2\right)-\sum_j\lambda_j\left|\langle j|\left[V-\mathrm{Tr}\left(\rho_{bc}(t)V\right)\mathbb{I}\right]|j\rangle\right|^2\right] \\
&\leq 4\mathrm{Tr}\left(\rho_{bc}(t)\left[V-\mathrm{Tr}\left(\rho_{bc}(t)V\right)\mathbb{I}\right]^2\right) = 4\left[\mathrm{Tr}\rho_{bc}(t)V^2-\left(\mathrm{Tr}\rho_{bc}(t)V\right)^2\right],
\end{aligned}
\tag{102}
$$

with $|j\rangle$ the eigenstate of $\rho_{bc}(t)$ corresponding to the eigenvalue $\lambda_j$. Combining Eqs. (100,101), we arrive at Eq. (95). Substituting the bound in Eq. (95) into Eq. (71) proposed by Definition 1, we immediately obtain the general upper bound Eq. (96) for the quantum advantage. $\square$

Theorem 3 sets the ultimate limit on quantum advantage, and more importantly, the quantum advantage limit can be attained by constructing the optimal charging Hamiltonian. We will demonstrate it in the next subsection.

## D. Attainability of the GCP bound

In this section, we first show the necessary and sufficient conditions for saturation of the GCP bound, for batteries with non-degenerate ground state, which are listed as follows.

(I) Saturation of $p_0 \leq 1 - W/W_{\max}$, requiring that the battery be in a superposition of the ground-state and the excited state $|\Psi_b\rangle = c_0|E_0\rangle + c_1|E_{\max}\rangle$ with $\langle E_{\max}|H_b|E_{\max}\rangle = E_{\max}$ and $\langle E_0^\alpha|E_{\max}\rangle = 0$ for $\forall\alpha$, where $|E_{\max}\rangle$ need not be an eigenstate of $H_b$.

(II) Saturation of $D\left[\rho_b(0), \tilde{\rho}_b(t)\right] \leq D\left[\tilde{\rho}_{bc}(0), \tilde{\rho}_{bc}(t)\right]$, requiring no distinguishability is lost under partial trace over the degrees of freedom of the charger.

(III) Saturation of $D\left[\tilde{\rho}_{bc}(0), \tilde{\rho}_{bc}(t)\right] \leq \int_0^t d\tilde{l}$, requiring the battery-charger system evolves along the geodesic in the interaction picture, with constant energy fluctuation.

(IV) Saturation of $\sqrt{\mathcal{F}\left[\tilde{\rho}_{bc}, \frac{d}{dt}\tilde{\rho}_{bc}\right]} \leq 2\Delta V\left[\rho_{bc}\right]$, requiring the QFI along the battery–charger evolution trajectory reduces to the energy fluctuation of the charging Hamiltonian, in the interaction picture.

(V) Saturation of $\Delta V\left[\rho_{bc}\right] \leq V_{\max}$, requiring that the energy fluctuation be maximized $\Delta V\left[\rho_{bc}(t)\right] = V_{\max}$ throughout the charging process.

Conditions (II)–(V) are, in sequence, the saturation conditions for the inequalities listed in Eq. (101). Only condition (I) is not direct, which corresponds to the saturation condition of inequality chain in Eq. (99). We will briefly show this point. We first prove the necessity, saturation of the first inequality in Eq. (99) indicates that the passive state is the ground state $|E_0\rangle$, which holds if and only if the battery state is pure. Saturation of the final inequality in Eq. (99) is achieved if and only if $\mathrm{Tr}\rho_b A = 0$, where $A = \frac{1}{n}\sum_{\alpha=1}^n P_0^\alpha - P_0$ is non-negative, $P_0^\alpha = |E_0^\alpha\rangle\langle E_0^\alpha|$ and $P_0 = |E_0\rangle\langle E_0|$. This condition is equivalent to requiring that $\rho_b$ be supported on the kernel of $A$, i.e., $\mathrm{supp}(\rho_b) \subseteq \ker(A)$, where the kernel is spanned by the initially ground state $|E_0\rangle$ and its orthogonal states. Consequently, the battery state reads

$$
|\Psi_b\rangle = c_0|E_0\rangle + c_1|e\rangle, \tag{103}
$$

where $|e\rangle$ can be any state (need no be an eigenstate of $H_b$) satisfying $\langle E_0^\alpha|e\rangle = 0$ for $\forall\alpha$, and normalized vector $|\Psi_b\rangle$ yields $|c_0|^2 = 1 - |c_1|^2$. Substituting Eq. (103) into Eq. (97), i.e., the second inequality in Eq. (99), we have

$$
\begin{aligned}
\langle\Psi_b|H_b|\Psi_b\rangle - E_0 &= \left(|c_0|^2 - 1\right)E_0 + |c_1|^2\langle e|H_b|e\rangle = \left(\langle e|H_b|e\rangle - E_0\right)\left(1 - |c_0|^2\right) \\
&\leq \sum_{\alpha=1}^n\left(E_{\max}^\alpha - E_0^\alpha\right)\left(1 - p_0^\alpha\right) = \left(E_{\max} - E_0\right)\left(1 - \frac{1}{n}\sum_{\alpha=1}^n p_0^\alpha\right).
\end{aligned}
\tag{104}
$$

Note that $|c_0|^2 = p_0$ is the ground-state population of the battery state, the equality $p_0 = |c_0|^2 = \frac{1}{n}\sum_{\alpha=1}^{n} p_0^{\alpha}$ holds when the final inequality in Eq. (99) is saturated. Hence Eq. (104) is equivalent to

$$\langle e| H_b |e\rangle (1 - |c_0|^2) \leq E_{\max} \left( 1 - \frac{1}{n} \sum_{\alpha=1}^{n} p_0^{\alpha} \right). \tag{105}$$

Except for the trivial case $p_0 = 1$, the above inequality is saturated if and only if $\langle e| H_b |e\rangle = E_{\max}$, it indicates that the excited state $|e\rangle$ corresponds to the maximum internal energy $\langle e|H_b|e\rangle = E_{\max}$, we denote $|e\rangle \equiv |E_{\max}\rangle$. The necessity is proven. The sufficiency is obvious, the ergotropy of the state $|\Psi_b\rangle = c_0 |E_0\rangle + c_1 |E_{\max}\rangle$ takes the form of

$$W(|\Psi_b\rangle) = (1 - |c_0|^2)(E_{\max} - E_0) = (1 - |c_0|^2) W_{\max}, \tag{106}$$

which coincides with the right-hand side of Eq. (99). The sufficiency is proven.

Based on conditions (I)–(V), we now derive several physically intuitive implications.

**Corollary 1.-** The charging Hamiltonian $V$ saturating the GCP bound is not responsible for transferring probabilities among the occupied states, rather, its only role is to promote population from the kernel to the support of $\rho_{bc}(t)$. Explicitly,

$$\Pi_{\text{supp}[\rho_{bc}(t)]} V \Pi_{\text{supp}[\rho_{bc}(t)]} \propto \Pi_{\text{supp}[\rho_{bc}(t)]}, \tag{107}$$

where $\Pi_{\text{supp}[\rho_{bc}(t)]} = \sum_{j:\lambda_j>0} |j\rangle \langle j|$ with $|j\rangle$ the eigenstate of $\rho_{bc}(t) = \sum_j \lambda_j |j\rangle \langle j|$.

**Proof.-** Corollary 1 is the equivalent statement of condition (IV), in which the energy fluctuation reduces to the QFI. The form of QFI can be conveniently expressed as $\mathcal{F}\left[\tilde{\rho}_{bc}(t), \frac{d}{dt}\tilde{\rho}_{bc}(t)\right] = \text{Tr}\tilde{\rho}_{bc}(t)\tilde{L}^2$, where $\tilde{L}$ is determined by the symmetric logarithmic derivative

$$\frac{d}{dt}\tilde{\rho}_{bc}(t) = \frac{1}{2} \left( \tilde{\rho}_{bc}(t)\tilde{L} + \tilde{L}\tilde{\rho}_{bc}(t) \right). \tag{108}$$

Combining the symmetric logarithmic derivative and the von Neumann equation $\frac{d}{dt}\tilde{\rho}_{bc}(t) = -i\left[\tilde{V}, \tilde{\rho}_{bc}(t)\right]$ yields the explicit form of $\tilde{L}$, which is given by

$$\left\langle \tilde{j} \right| \tilde{L} \left| \tilde{k} \right\rangle = 2i \frac{\lambda_j - \lambda_k}{\lambda_j + \lambda_k} \left\langle \tilde{j} \right| \tilde{V} \left| \tilde{k} \right\rangle = 2i \frac{\lambda_j - \lambda_k}{\lambda_j + \lambda_k} \langle j| V |k\rangle \equiv 2i \frac{\lambda_j - \lambda_k}{\lambda_j + \lambda_k} V_{jk}, \tag{109}$$

where we have defined $V_{jk} = \langle j| V |k\rangle$. Substituting $\tilde{L}$ into the QFI expression $\mathcal{F}\left[\tilde{\rho}_{bc}(t), \frac{d}{dt}\tilde{\rho}_{bc}(t)\right] = \text{Tr}\tilde{\rho}_{bc}(t)\tilde{L}^2$, we have

$$\begin{aligned} \mathcal{F}\left[\tilde{\rho}_{bc}(t), \frac{d}{dt}\tilde{\rho}_{bc}(t)\right] =& 2 \sum_{j,k} \frac{(\lambda_j - \lambda_k)^2}{\lambda_j + \lambda_k} |V_{jk}|^2 = 2 \sum_{j,k} (\lambda_j + \lambda_k) \left( \frac{\lambda_j - \lambda_k}{\lambda_j + \lambda_k} \right)^2 |V_{jk}|^2 \\ =& 4 \sum_{j,k} \lambda_j \left( \frac{\lambda_j - \lambda_k}{\lambda_j + \lambda_k} \right)^2 |V_{jk}|^2. \end{aligned} \tag{110}$$

On the other hand, the square of fluctuation of the generator $V$ reads

$$\left( \Delta \tilde{V} [\tilde{\rho}_{bc}(t)] \right)^2 = \left( \Delta V [\rho_{bc}(t)] \right)^2 = \sum_{j,k} \lambda_j |V_{jk}|^2 - (\text{Tr}\rho V)^2. \tag{111}$$

Subtracting Eq. (110) from Eq. (111), we obtain

$$
\begin{aligned}
4\left(\Delta\tilde{V}\left[\tilde{\rho}_{bc}(t)\right]\right)^2 - \mathcal{F}\left[\tilde{\rho}_{bc}(t), \frac{d}{dt}\tilde{\rho}_{bc}(t)\right] &= 4\sum_{j,k}\lambda_j\left[1 - \left(\frac{\lambda_j - \lambda_k}{\lambda_j + \lambda_k}\right)^2\right]|V_{jk}|^2 - 4\left(\mathrm{Tr}\rho V\right)^2 \\
&= 16\sum_{j,k}\frac{\lambda_j^2\lambda_k}{(\lambda_j + \lambda_k)^2}|V_{jk}|^2 - 4\left(\mathrm{Tr}\rho V\right)^2 \\
&= 4\sum_{j}\lambda_j V_{jj}^2 - 4\left(\mathrm{Tr}\rho V\right)^2 + 16\sum_{j\neq k}\frac{\lambda_j^2\lambda_k}{(\lambda_j + \lambda_k)^2}|V_{jk}|^2 \\
&= 4\sum_{j}\lambda_j\left(V_{jj} - \mathrm{Tr}\rho V\right)^2 + 16\sum_{j\neq k}\frac{\lambda_j^2\lambda_k}{(\lambda_j + \lambda_k)^2}|V_{jk}|^2 \\
&= 4\sum_{j}\lambda_j\left(V_{jj} - \mathrm{Tr}\rho V\right)^2 + 8\sum_{j\neq k}\frac{\lambda_j\lambda_k}{(\lambda_j + \lambda_k)^2}|V_{jk}|^2 \geq 0,
\end{aligned}
\tag{112}
$$

where the equality holds if and only if

$$
V_{jk} = \begin{cases} \mathrm{Tr}\rho_{bc}(t)V, & \text{if } j = k,\ \lambda_j > 0 \\ 0, & \text{if } j \neq k,\ \lambda_j\lambda_k > 0, \end{cases}
\tag{113}
$$

it indicates that $V$ within the support of $\rho_{bc}(t)$ is proportional to the projection operator $\Pi_{\text{supp}}$ onto that support. This condition is trivial for the pure battery-charger state. $\square$

Note that Corollary 1 indicates that condition (IV) is automatically satisfied for a pure battery–charger state. However, the converse does not generally hold, condition (IV) does not require the battery-charger state to be pure. That is, a pure battery-charger system may induce the charging power gain, but by a designed charging Hamiltonian, the mixed charger states also present potential to exhibit quantum advantages.

**Corollary 2.-** For QBs with non-degenerate ground states, the MCP involving battery–charger correlations or energy transformation cannot saturate the GCP bound throughout any finite, continuous charging interval.

**Proof.-** A bipartite state is a product state if its reduced state is pure. Condition (I) requires the reduced battery state to be pure, the battery-charger system is therefore in a product state

$$
\rho_{bc}(t) = |\Psi_b(t)\rangle\langle\Psi_b(t)| \otimes \rho_c(t),
\tag{114}
$$

where

$$
|\Psi_b(t)\rangle = c_0(t)|E_0\rangle + c_1(t)|E_{\max}\rangle
\tag{115}
$$

with initial condition $c_0(0) = 1$. For a battery-charger state Eq. (114), since both $\tilde{\rho}_{bc}(0)$ and $\tilde{\rho}_{bc}(t)$ are product states, with a pure battery component, the fidelity factorizes exactly as [15]

$$
\begin{aligned}
F\left[\tilde{\rho}_{bc}(0), \tilde{\rho}_{bc}(t)\right] &= F\left[|E_0\rangle\langle E_0|,\, |\Psi_b(t)\rangle\langle\Psi_b(t)|\right] \cdot F\left[\rho_c(0), \tilde{\rho}_c(t)\right] \\
&= p_0 \cdot F\left[\rho_c(0), \tilde{\rho}_c(t)\right] \leq F\left[\rho_b(0), \tilde{\rho}_b(t)\right] = p_0.
\end{aligned}
\tag{116}
$$

The condition (II) indicates non-contractivity under partial trace, that is, the above inequality is saturated, meaning that $F\left[\rho_c(0), \tilde{\rho}_c(t)\right] = 1$ for $p_0 > 0$, which holds if and only if [15]

$$
\rho_c(t) = e^{-iH_c t}\rho_c(0)e^{iH_c t}.
\tag{117}
$$

When $p_0 = 0$, the condition (I) requires the battery state is fully charged $|\Psi_b\rangle = |E_{\max}\rangle$. It indicates that the charger energy is conserved $\mathrm{Tr}\rho_c(t)H_c = \mathrm{Tr}\rho_c(0)H_c$ throughout the charging process. Eqs. (114,117) yields that when both conditions (I) and (II) are met simultaneously, the charger neither supplies energy to the battery nor establishes correlations with the battery through interaction, which is exactly the definition of the DCP. $\square$

In fact, condition (II) applies only to QBs with a non-degenerate ground state. As for the case of degenerate ground states, a pure battery state is no longer necessary for saturation of the GCP bound.

**Theorem 4.-** The GCP bound can be attained by the direct charging interaction

$$
V_{opt} = iV_{\max}\left[e^{-i(H_b - E_0\mathbb{I}_b)t}|E_{\max}\rangle\langle E_0| - h.c.\right] \otimes \mathbb{I}_c
\tag{118}
$$

with $\mathbb{I}_b$ and $\mathbb{I}_c$ the identities acting on the battery and charger space, respectively. In contrast, the MCPs cannot achieve the GCP bound throughout any finite, continuous charging interval, for QBs with non-degenerate ground state.

**Proof.-** We calculate in the interaction picture for the sake of simplicity, in which the Hamiltonian reads

$$\tilde{V}_{opt} = V_{\max}\sigma_y \otimes \mathbb{I}_c, \tag{119}$$

where $\sigma_y$ is the Pauli operator in the two-level subspace spanned by the basis $\{|E_0\rangle, |E_{\max}\rangle\}$. The corresponding evolution operator can be easily calculated as

$$\tilde{U}(t) = \left[\cos\left(V_{\max}t\right)\mathbb{I}_2 - i\sin\left(V_{\max}t\right)\sigma_y\right] \otimes \mathbb{I}_c. \tag{120}$$

Hence the battery-charger state evolves as

$$|\Psi_{bc}(t)\rangle = \left[\cos(V_{\max}t)e^{-iE_0t}|E_0\rangle + \sin(V_{\max}t)e^{-iH_bt}|E_{\max}\rangle\right] \otimes e^{-iH_ct}|\Psi_c(0)\rangle, \tag{121}$$

and the corresponding fluctuation of the charging Hamiltonian remains unchanged during charging,

$$\Delta V\left[\rho_{bc}(t)\right] = \Delta\tilde{V}\left[\tilde{\rho}_{bc}(t)\right] = \sqrt{\left\langle\tilde{\Psi}_{bc}(t)\right|\tilde{V}^2\left|\tilde{\Psi}_{bc}(t)\right\rangle - \left(\left\langle\tilde{\Psi}_{bc}(t)\right|\tilde{V}\left|\tilde{\Psi}_{bc}(t)\right\rangle\right)^2} = V_{\max}. \tag{122}$$

The ergotropy of the battery can be immediately calculated as

$$\begin{aligned} W\left[\rho_b(t)\right] = \mathrm{Tr}H_b\rho_b(t) - E_0 &= E_0\cos^2(V_{\max}t) + E_{\max}\sin^2(V_{\max}t) - E_0 \\ &= (E_{\max} - E_0)\sin^2(V_{\max}t) = W_{\max}\sin^2(V_{\max}t). \end{aligned} \tag{123}$$

Solving for the charging time $t$ yields

$$P(t) = \frac{W(t)}{t} = \frac{V_{\max}W(t)}{\arcsin\sqrt{W(t)/W_{\max}}} = P_{\max}(t), \tag{124}$$

which achieves the GCP bound in Eq. (95). On the other hand, the proof that MCP cannot saturate the GCP bound is given in the above Corollary 2. $\square$

## E. Quantum advantage without inter-cell entanglement

In the previous subsection, we constructed the optimal charging protocol saturating the GCP bound, in which the entanglement among cells is exhibited, without any battery-charger correlation. A natural question arises, can quantum advantage be achieved by merely introducing quantum correlations between the battery and the charger? If possible, does it indirectly induce the inter-cell correlation to obtain the quantum advantage, or does it directly bring the quantum advantage? To answer this question, we consider a special type of MCP to characterize the role of quantum correlation between the battery and charger in charging power gain.

**Theorem 5.-** Let $E_0$ and $E_1$ denote the ground-state and 1st-excited-state energies of a QB. For a special type of the MCPs, if the battery maintains a diagonal form under a fixed basis containing $|E_0\rangle$, one can obtain the upper bound of the charging power as

$$P(t) \leq P_{\max}^{bcq} = \begin{cases} \frac{V_{\max}W(t)}{\arcsin\sqrt{\frac{W(t)}{\Delta}}}, & W(t) \leq \frac{\Delta}{2}, \\ \frac{V_{\max}W(t)}{\arcsin\sqrt{\frac{W(t)+\delta}{W_{\max}+\delta}}}, & otherwise, \end{cases} \tag{125}$$

where $\Delta = E_{\max} - E_1$ and $\delta = E_1 - E_0$. The inequality can be saturated by the battery-charger entangled state without any quantum correlation among the battery cells.

**Proof.-** We consider charging protocols for which the battery state takes the form

$$\rho_b(t) = \sum_{j\geq 0}\lambda_j(t)\,|\lambda_j\rangle\langle\lambda_j| \tag{126}$$

with $\lambda_0 = p_0$ the eigenvalue in terms of the ground state $|\lambda_0\rangle = |E_0\rangle$. For the sake of convenience, denote the eigenvalues in descending order as

$$\lambda_{[0]} \geq \lambda_{[1]} \geq \cdots . \tag{127}$$

Then the passive-state energy can be expressed as

$$E_{ps} = \mathrm{Tr}\rho_{ps} H_b = \sum_{j=0} \lambda_{[j]} E_j. \tag{128}$$

Correspondingly, the ergotropy of the battery can be evaluated by an upper bound as

$$\begin{aligned}
W(t) &= \sum_{\alpha=1}^{n} \mathrm{tr}\rho_b^\alpha H_b^\alpha - E_{ps} = \sum_{\alpha=1}^{n} \left(\mathrm{Tr}\rho_b^\alpha H_b^\alpha - E_0^\alpha\right) - (E_{ps} - E_0) \\
&= \sum_{\alpha=1}^{n} \left[ \sum_{j\geq 1} p_j^\alpha \left(E_j^\alpha - E_0^\alpha\right) \right] - (E_{ps} - E_0) \leq \sum_{\alpha=1}^{n} \left(E_{\max}^\alpha - E_0^\alpha\right)(1 - p_0^\alpha) - (E_{ps} - E_0) \\
&= (E_{\max} - E_0) \left( 1 - \frac{1}{n} \sum_{\alpha=1}^{n} p_0^\alpha \right) - (E_{ps} - E_0) \leq (E_{\max} - E_0)(1 - p_0) - (E_{ps} - E_0),
\end{aligned} \tag{129}$$

where the first inequality is derived from the constraint (i) in Eq. (7). To eliminate passive-state energy from the bound, we minimize the passive-state energy over all the eigenvalue spectrum at a fixed ground-state population. First, for the case of $p_0 \geq 1/2$, we have $p_0 \geq p_j$ for $\forall j > 0$, hence the passive-state energy is lower bounded by

$$E_{ps} = p_0 E_0 + \sum_{[j]\neq 0} \lambda_{[j]} E_j \geq p_0 E_0 + E_1 \sum_{[j]\neq 0} \lambda_{[j]} = p_0 E_0 + E_1(1 - p_0). \tag{130}$$

For the case of $p_0 < 1/2$, indicating that $p_0 = \lambda_0 \leq 1 - p_0$. Meanwhile, we have $\lambda_j \leq \sum_{k>0} \lambda_k = 1 - p_0$ for $\forall j > 0$. Consequently, no eigenvalue of $\rho_b(t)$ can exceed the total excited-state population $1 - p_0$. Hence the largest eigenvalue $\lambda_{[0]}$ satisfies$\lambda_{[0]} \leq 1 - p_0$. By using this inequality, we find that the passive-state energy is lower bounded by

$$\begin{aligned}
E_{ps} =& \lambda_{[0]} E_0 + \sum_{j>0} \lambda_{[j]} E_j \geq \lambda_{[0]} E_0 + E_1 \sum_{j>0} \lambda_{[j]} \\
=& \lambda_{[0]} E_0 + (1 - \lambda_{[0]}) E_1 = (1 - \lambda_{[0]})(E_1 - E_0) + E_0 \\
\geq& p_0 (E_1 - E_0) + E_0.
\end{aligned} \tag{131}$$

Combining Eqs. (129,130,131), we find the following inequality relating the ergotropy to the ground-state population,

$$W(t) \leq \begin{cases} (1 - p_0)(E_{\max} - E_1), & \text{if } p_0 \geq 1/2 \\ W_{\max} - p_0 \left[W_{\max} + (E_1 - E_0)\right], & \text{otherwise.} \end{cases} \tag{132}$$

Inverting the above energy-population relationship yields

$$p_0 \leq \begin{cases} 1 - \frac{W(t)}{E_{\max} - E_1}, & \text{if } W(t) \leq \frac{E_{\max} - E_1}{2} \\ \frac{W_{\max} - W(t)}{W_{\max} + (E_1 - E_0)}, & \text{if } \frac{E_{\max} - E_1}{2} < W(t) \leq E_{\max} - E_0. \end{cases} \tag{133}$$

Following the derivation steps in Eqs. (100,101), the monotonicity of function $\arccos(x)$ together with the inequality chain $D\left[\rho_b(0), \rho_b(t)\right] \leq \int_0^t ds \Delta V\left[\rho_{bc}(s)\right] \leq V_{\max} t$ gives

$$\Theta\left[W(t)\right] \leq \int_0^t ds \Delta V\left[\rho_{bc}(s)\right] \leq V_{\max} t, \tag{134}$$

where

$$\Theta\left[W(t)\right] = \begin{cases} \arcsin\sqrt{\frac{W(t)}{E_{\max} - E_1}}, & \text{if } W(t) \leq \frac{E_{\max} - E_1}{2} \\ \arcsin\sqrt{\frac{W(t) + E_1 - E_0}{W_{\max} + E_1 - E_0}}, & \text{if } \frac{E_{\max} - E_1}{2} < W(t) \leq E_{\max} - E_0. \end{cases} \tag{135}$$

The above time-energy inequality immediately yields the charging power bound Eq. (125). $\square$

Next, we show that the power limit Eq. (125) can be attained by an MCP without generating inter-cell quantum correlation. As evidence, take an identical copy of the battery as the charger, initially prepared in the maximally excited state $|E_{\max}\rangle_c$. The battery–charger interaction is then described by the charging Hamiltonian

$$V_{bcq} = V_{\max}(|E_{\max}\rangle_b\langle E_0| \otimes |E_0\rangle_c\langle E_{\max}| + h.c.). \tag{136}$$

The charging Hamiltonian $V_{bcq}$ acts only on the effective two-level subspace spanned by a pair of product states $|0\rangle = |E_0\rangle_b|E_{\max}\rangle_c$ and $|1\rangle = |E_{\max}\rangle_b|E_0\rangle_c$. In this subspace, resonance makes the intrinsic Hamiltonian of the battery-charger system proportional to the identity, so it does not contribute to the dynamics. Since $V_{bcq}^2 = V_{\max}^2\,(|0\rangle\langle 0| + |1\rangle\langle 1|)$, the corresponding evolution operator reads

$$U_{bcq}(t) = \cos\left(V_{\max}t\right)(|0\rangle\langle 0| + |1\rangle\langle 1|) - i\sin\left(V_{\max}t\right)(|0\rangle\langle 1| + h.c.), \tag{137}$$

giving the evolving state

$$|\Psi_{bc}(t)\rangle = \cos\left(V_{\max}t\right)|E_0\rangle_b|E_{\max}\rangle_c - i\sin\left(V_{\max}t\right)|E_{\max}\rangle_b|E_0\rangle_c. \tag{138}$$

Tracing out the charger yields a battery product state with no inter-cell quantum correlations,

$$\rho_b(t) = \cos^2\left(V_{\max}t\right)|E_0\rangle\langle E_0| + \sin^2\left(V_{\max}t\right)|E_{\max}\rangle\langle E_{\max}|. \tag{139}$$

The ergotropy is

$$W(t) = \begin{cases} \sin^2\left(V_{\max}t\right)(E_{\max} - E_1), & \text{if } t \in \left[0, \frac{\pi}{4V_{\max}}\right] \\ \sin^2\left(V_{\max}t\right)(W_{\max} + E_1 - E_0) - (E_1 - E_0), & \text{if } t \in \left[\frac{\pi}{4V_{\max}}, \frac{\pi}{2V_{\max}}\right]. \end{cases} \tag{140}$$

Solving for the charging time $t$ yields

$$t = \begin{cases} \frac{1}{V_{\max}} \arcsin\sqrt{\frac{W(t)}{E_{\max}-E_1}}, & \text{if } W(t) \in \left[0, \frac{E_{\max}-E_1}{2}\right] \\ \frac{1}{V_{\max}} \arcsin\sqrt{\frac{W(t)+E_1-E_0}{W_{\max}+E_1-E_0}}, & \text{otherwise.} \end{cases} \tag{141}$$

The charging power $W(t)/t$ is exactly the power limit $P_{\max}^{bcq}(t)$ Eq. (125). It indicates that the bound is attainable.

Note that $P_{\max}^{bcq}$ coincides with $P_{\max}$ Eq. (95) at full charge, where $W(t) = W_{\max}$. Furthermore, for large $n \gg 1$, $\Delta \approx E_{\max} - E_0$ in the early stages of charging. While in the late stage $W_{\max} \geq W(t) \gg \delta$. Thus the bounds $P_{\max}^{bcq}$ and $P_{\max}$ coincide in the thermodynamic limit. In particular, for QBs with degenerate ground states, in which $\delta = 0$ and $\Delta = W_{\max}$, so that $P_{\max}^{bcq}$ reduces to the GCP bound $P_{\max}$ in Eq. (95) for any $n$. Therefore, even in the absence of inter-cell quantum correlations, the maximal quantum advantage does not require quantum correlation between QBs, since the required correlation can be established between the QBs and the chargers.

## F. Quantum advantage by quantum correlation without entanglement

In all charging protocols discussed so far, their quantum advantages originate from entanglement. This raises a natural question. Can the quantum correlations without entanglement bring about quantum advantages? We now go one step further and show that entanglement itself is not necessary, quantum correlations without entanglement can also enhance the charging power.

Consider a two-level charger described by $H_c = E_g\,|g\rangle\,\langle g| + E_e\,|e\rangle\,\langle e|$ initially prepared in the maximally mixed state $\rho_c(0) = \frac{\mathbb{I}_c}{2} = \frac{1}{2}\,(|g\rangle\,\langle g| + |e\rangle\,\langle e|)$. During charging, the charger interacts with the battery via

$$\tilde{V} = V_{\max}\sigma_b^y \otimes \sigma_c^z \tag{142}$$

in the interaction picture, where $\sigma_b^\alpha$ and $\sigma_c^\alpha$ denote the Pauli operators acting on the two-level space spanned by the bases $\{|E_0\rangle_b, |E_{\max}\rangle_b\}$ and $\{|g\rangle_c, |e\rangle_c\}$, respectively. Correspondingly, the evolution operator reads

$$\tilde{U}(t) = e^{-i\tilde{V}t} = \cos\left(V_{\max}t\right)\mathbb{I}_b \otimes \mathbb{I}_c - i\sin\left(V_{\max}t\right)\sigma_b^y \otimes \sigma_c^z, \tag{143}$$

Applying the evolution operator to the initial state $\rho_{bc}(0) = |E_0\rangle\langle E_0| \otimes \frac{\mathbb{I}_c}{2}$, we obtain

$$
\begin{aligned}
\tilde{\rho}_{bc}(t) = \tilde{U}(t)\rho_{bc}(0)\tilde{U}^\dagger(t) =& \cos^2(V_{\max}t)\,|E_0\rangle\langle E_0| \otimes \frac{\mathbb{I}}{2} \\
& + \sin^2(V_{\max}t)\,|E_{\max}\rangle\langle E_{\max}| \otimes \frac{\mathbb{I}_c}{2} + \frac{1}{2}\cos(V_{\max}t)\sin(V_{\max}t)\,\sigma_b^x \otimes \sigma_c^z \\
=& \frac{1}{2}\left[\left|\Psi_b^+\right\rangle\left\langle\Psi_b^+\right| \otimes |g\rangle\langle g| + \left|\Psi_b^-\right\rangle\left\langle\Psi_b^-\right| \otimes |e\rangle\langle e|\right]
\end{aligned}
\tag{144}
$$

with $\left|\Psi_b^\pm\right\rangle = \cos(V_{\max}t)\,|E_0\rangle \pm \sin(V_{\max}t)\,|E_{\max}\rangle$. One can immediately find that the battery and the charger are quantum correlated but separable, the joint state carries nonzero quantum discord when the two battery branches are distinct and nonorthogonal, the discord vanishes at $t = 0,\ \pi/(4V_{\max}),\ \pi/(2V_{\max})$.

Tracing over the degrees of freedom of the charger, the coherent off-diagonal terms in the battery state vanish completely, leaving an incoherent battery state

$$
\tilde{\rho}_b(t) = \cos^2(V_{\max}t)\,|E_0\rangle\langle E_0| + \sin^2(V_{\max}t)\,|E_{\max}\rangle\langle E_{\max}|\,, \tag{145}
$$

which coincides with the battery state in Eq. (139) and therefore saturates the bound Eq. (125). Since the ergotropy depends only on the state of battery, and is independent of the explicit form of the charging Hamiltonian, the entanglement-free MCP proposed in this subsection achieves the same charging power as the protocol proposed in the previous subsection, at the same energy cost of

$$
\begin{aligned}
\Delta V[\rho_{bc}(t)] =& \Delta\tilde{V}[\tilde{\rho}_{bc}(t)] = \sqrt{\mathrm{Tr}\tilde{\rho}_{bc}(t)\tilde{V}^2 - \left[\mathrm{Tr}\tilde{\rho}_{bc}(t)\tilde{V}\right]^2} \\
=& \sqrt{V_{\max}^2\mathrm{Tr}\tilde{\rho}_{bc}(t)\mathbb{I}_b \otimes \mathbb{I}_c - \left[\frac{1}{2}\cos(V_{\max}t)\sin(V_{\max}t)\,\mathrm{Tr}\sigma_b^x\sigma_b^y \otimes \mathbb{I}_c\right]^2} = V_{\max},
\end{aligned}
\tag{146}
$$

and exhibits quantum advantages.

Overall, quantum correlations, not necessarily entanglement, can enhance the charging power. The quantum advantage may originate from either the quantum correlation among cells or between the battery and the charger. For QBs with a non-degenerate ground state, the battery-charger correlations inevitably produce mixed battery states, raising the passive-state energy above the ground-state energy, and prevents the battery from attaining the maximal ergotropy, while battery–charger correlations are present during intermediate charging. This is an inherent disadvantage of mediated charging. For batteries with degenerate ground states, the gap between the MCP and the DCP vanishes, and both protocols can achieve the maximal quantum advantage.

## III. EXAMPLES: QUANTUM ADVANTAGES OF TYPICAL BATTERY MODELS

In this section, we provide a detailed derivation of explicit expressions for the evolved state, ergotropy, and charging time for typical charging protocols presented in the main text. Consider a battery consisting of $n$ spin-1/2 cells described by the Hamiltonian $H_b = \omega J_z$ with $J_z = \frac{1}{2}\sum_{\alpha=1}^n \sigma_z^\alpha$. Taking the maximal excited energy of each cell as the maximal eigenvalue of $H_b^\alpha$, we have $W_{\max} = n\omega$. The charger is a single-mode optical cavity with $H_c = \omega b^\dagger b$, initially containing $n$ photons. For a fair comparison across protocols, we intentionally tune the driving amplitude or battery-charger coupling strength so that $\max_{t\geq 0} \Delta V[\rho_{bc}(t)] = V_{\max}$ holds for all the charging protocols.

### A. The optimal DCP

The optimal DCP engineers an effective $n$-photon transition between the ground and maximally excited level via

$$
V_{dcp}(t) = \frac{V_{\max}}{n!}\left[J_+^n e^{-in\omega t} + J_-^n e^{in\omega t}\right], \tag{147}
$$

with $J_\pm = J_x \pm iJ_y$. Since $J_+^n|-n/2\rangle = n!|+n/2\rangle$ and $J_-^n|+n/2\rangle = n!|-n/2\rangle$, this Hamiltonian acts nontrivially only within the two-level subspace spanned by $\{|J_z = -n/2\rangle, |J_z = +n/2\rangle\}$.

For simplicity, we work in the interaction picture, where $\tilde{X} = e^{i\omega J_z t} X e^{-i\omega J_z t}$. Noting that $e^{i\omega J_z t} J_\pm^n e^{-i\omega J_z t} = e^{\pm in\omega t} J_\pm^n$, the charging Hamiltonian reads

$$\tilde{V}_{dcp} = \frac{V_{\max}}{n!} \left( J_+^n + J_-^n \right). \tag{148}$$

The corresponding time-evolution operator is

$$\tilde{U}_{dcp}(t) = e^{-i\tilde{V}_{dcp}t} = \cos(V_{\max}t)\mathbb{I}_2 - \frac{i}{n!}\sin(V_{\max}t)\left( J_+^n + J_-^n \right) \tag{149}$$

with $\mathbb{I}_2$ the identity in the subspace spanned by $\left\{ \left|-\frac{n}{2}\right\rangle, \left|+\frac{n}{2}\right\rangle \right\}$, giving the evolving state

$$\begin{aligned} |\Psi_b(t)\rangle = e^{-i\omega J_z t}\tilde{U}_{dcp}(t)|-n/2\rangle &= e^{-i\omega J_z t}\left[ \cos(V_{\max}t)\left|-\frac{n}{2}\right\rangle - i\sin(V_{\max}t)\left|+\frac{n}{2}\right\rangle \right] \\ &= e^{i\frac{n\omega}{2}t}\cos(V_{\max}t)\left|-\frac{n}{2}\right\rangle - i\,e^{-i\frac{n\omega}{2}t}\sin(V_{\max}t)\left|+\frac{n}{2}\right\rangle, \end{aligned} \tag{150}$$

in the Schrödinger picture. The ergotropy reads

$$\begin{aligned} W(t) = \langle\Psi_b(t)|H_b|\Psi_b(t)\rangle + \frac{n}{2}\omega &= \left(1 - \cos^2(V_{\max}t)\right)\frac{n}{2}\omega + \sin^2(V_{\max}t)\frac{n}{2}\omega \\ &= \frac{n\omega}{2}\left[1 - \cos(2V_{\max}t)\right] = n\omega\sin^2(V_{\max}t). \end{aligned} \tag{151}$$

Solving for the charging time $t = \arcsin\sqrt{W(t)/W_{\max}}/V_{\max}$, we obtain $P(t) = W(t)/t = P_{\max}(t)$.

## B. The optimal MCP

For the optimal MCP, the optical cavity injects all photons into the battery at once under resonance to flip the collective spin. This interaction can be described by the following charging Hamiltonian,

$$V_{mcp} = \frac{V_{\max}}{(n!)^{3/2}}\left[ (J_+)^n b^n + (J_-)^n (b^\dagger)^n \right] \tag{152}$$

with $J_\pm = J_x \pm iJ_y$ the collective raising and lowering operator. Squaring gives

$$V_{mcp}^2 = \left[ \frac{V_{\max}}{(n!)^{3/2}} \right]^2 \left[ (J_+)^{2n}b^{2n} + (J_-)^{2n}(b^\dagger)^{2n} + (J_+)^n(J_-)^n b^n(b^\dagger)^n + (J_-)^n(J_+)^n(b^\dagger)^n b^n \right], \tag{153}$$

where the first three terms vanish due to $b^{2n}|n\rangle_c = 0$ and $(J_-)|-\frac{n}{2}\rangle_b = 0$. Applying

$$\begin{aligned} b^n|n\rangle_c = \sqrt{n!}|0\rangle_c, &\quad (b^\dagger)^n|0\rangle_c = \sqrt{n!}|n\rangle_c, \\ (J_+)^n|-n/2\rangle_b = n!|+n/2\rangle_b, &\quad (J_-)^n|+n/2\rangle = n!|-n/2\rangle_b, \end{aligned} \tag{154}$$

the last term yields $V_{mcp}^2 = V_{\max}^2\mathbb{I}_{2,b}\otimes\mathbb{I}_{2,c} = V_{\max}^2\mathbb{I}_{2,bc}$, where $\mathbb{I}_{2,c} = |0\rangle\langle 0| + |n\rangle\langle n|$ is the effective identity acting on the space of charger. Substituting Eq. (154) into the exponential operator defined by the Taylor expansion, we obtain

$$U_{mcp}(t) = e^{-iV_{mcp}t} = \cos(V_{\max}t)\mathbb{I} - i\sin(V_{\max}t)\sigma_{bc}^x, \tag{155}$$

where $\sigma_{bc}^x$ is the effective Pauli operator in the two-level subspace spanned by $\{|-n/2\rangle_b\otimes|n\rangle_c, |+n/2\rangle_b\otimes|0\rangle_c\}$. During charging, the evolution trajectory is confined in this effective two-level subspace, in which the intrinsic Hamiltonian of the battery-charger system is proportional to the identity $H_b + H_c \propto \mathbb{I}_2$, therefore does not contribute to the evolution.

Driven by the charging Hamiltonian Eq. (152), the battery-charger state undergoes Rabi oscillations in the two-level subspace, $\rho_{bc}(t) = |\Psi_{bc}(t)\rangle\langle\Psi_{bc}(t)|$ with

$$|\Psi_{bc}(t)\rangle = \cos(V_{\max}t)\,|-n/2\rangle_b\otimes|n\rangle_c - i\sin(V_{\max}t)\,|+n/2\rangle_b\otimes|0\rangle_c. \tag{156}$$

Tracing over the degrees of freedom of the charger, we obtain the reduced battery state

$$\rho_b(t) = \mathrm{Tr}_c\left(|\Psi_{bc}(t)\rangle\langle\Psi_{bc}(t)|\right) = \cos^2(V_{\max}t)|-n/2\rangle\langle -n/2| + \sin^2(V_{\max}t)|+n/2\rangle\langle +n/2|, \tag{157}$$

it can be observed that the population reads $p_0 = \cos^2(V_{\max}t)$ and $p_n = \sin^2(V_{\max}t)$, and $p_0 \geq p_n$ for $t \in [0, \pi/(4V_{\max})]$, $p_0 < p_n$ for $t \in (\pi/(4V_{\max}), \pi/(2V_{\max})]$. In the early and late stages of charging, the ergotropy reads

$$W(t) = \left[\frac{n}{2}\omega - \left(-\frac{n}{2}\omega + \omega\right)\right]\sin^2(V_{\max}t) = (n-1)\omega \sin^2(V_{\max}t), \ t \in [0, \pi/(4V_{\max})]. \tag{158}$$

and

$$\begin{aligned} W(t) =& -\frac{n}{2}\omega\left[\cos^2(V_{\max}t) - \sin^2(V_{\max}t)\right] + \frac{n}{2}\omega\sin^2(V_{\max}t) - \left[-\frac{n}{2}\omega + \omega\right]\cos^2(V_{\max}t) \\ =& n\omega\sin^2(V_{\max}t) - \omega\cos^2(V_{\max}t) = n\omega - \omega(n+1)\cos^2(V_{\max}t), \quad t \in \left(\frac{\pi}{4V_{\max}}, \frac{\pi}{2V_{\max}}\right], \end{aligned} \tag{159}$$

respectively. Solving the charging time $t$ yields

$$t = \begin{cases} \frac{\arcsin\sqrt{\frac{W(t)}{(n-1)\omega}}}{V_{\max}}, & \text{if } t \in \left[0, \frac{\pi}{4V_{\max}}\right] \\ \frac{\arccos\sqrt{\frac{n\omega - W(t)}{(n+1)\omega}}}{V_{\max}}, & \text{if } t \in \left(\frac{\pi}{4V_{\max}}, \frac{\pi}{2V_{\max}}\right] \end{cases} \tag{160}$$

and thus the charging power reads $P(t) = W(t)/t = P_{\max}^{bcq}$.

## C. The Dicke battery

For the Dicke model, the interaction between the battery and the charger is described by the charging Hamiltonian $V_{\text{dicke}}^{\text{full}} = gJ_x(b + b^\dagger)$. Under the rotating-wave approximation, the charging Hamiltonian reduces to

$$V_{\text{dicke}}^{\text{RWA}} = \frac{g}{2}(J_- b^\dagger + J_+ b). \tag{161}$$

We adopt the Holstein-Primakoff transformation

$$J_+ \approx \sqrt{n}\, a^\dagger, \quad J_- \approx \sqrt{n}\, a, \quad J_z \approx a^\dagger a - \frac{n}{2}, \tag{162}$$

where $\left[a, a^\dagger\right] = \mathbb{I}_b$. The following calculation applies only in the early stage of charging, when the number of excited spins is much smaller than the total number of spins. Substituting Eq. (162) into Eq. (161), the charging Hamiltonian can be reexpressed as

$$V_{\text{dicke}}^{\text{RWA}} \approx \frac{g}{2}\sqrt{n}(ab^\dagger + a^\dagger b). \tag{163}$$

with $g = 2V_{\max}/n$. For the sake of simplicity in calculation, let us turn to the Heisenberg picture, in which the operators evolve according to

$$\dot{a}(t) = -i\left[a(t), H\right] = -i\frac{g\sqrt{n}}{2}b(t), \ \dot{b}(t) = -i\left[b(t), H\right] = -i\frac{g\sqrt{n}}{2}a(t). \tag{164}$$

Taking the time derivative of the equation for $a(t)$ and substituting it into the equation for $b(t)$, we obtain

$$\ddot{a}(t) + \frac{ng^2}{4}a(t) = 0. \tag{165}$$

The general solution of the above equation reads

$$a(t) = A\cos\left(\frac{\sqrt{n}g}{2}t\right) + B\sin\left(\frac{\sqrt{n}g}{2}t\right). \tag{166}$$

The initial conditions $a(0) = a$ and $\dot{a}(0) = -i\frac{\sqrt{n}g}{2}b$ yield $A = a$ and $B = -ib$. Now the internal energy of the battery can be calculated as

$$\text{Tr}\rho_b(t)H_b = \frac{\omega}{2}\text{Tr}\left[\rho_b(0)\left(2a^\dagger(t)a(t) - n\right)\right] = n\omega\sin^2\left(\frac{V_{\max}t}{\sqrt{n}}\right) - \frac{n\omega}{2}, \tag{167}$$

which coincides with the internal energy of the battery under the optimal NQC protocol in Eq. (68). Due to the mixed state of the battery, the passive-state energy deviates from the ground-state energy. As a consequence, the charging power of the Dicke battery performs more poorly than the optimal NQC in terms of charging power, and therefore without exhibiting quantum advantage.

## D. A numerical simulation

For an intuitive comparison, we numerically simulate the quantum advantage under different charging protocols for $n = 2, 4, 10$, as shown in Fig. 1. In all panels, the dashed lines represent the NQC benchmark $\Gamma = 1$.

The optimal DCP (gold solid lines) saturates the GCP bound at $\Gamma = \sqrt{n}$ throughout the first charging cycle, and the corresponding plateau rises from approximately 1.4 for $n = 2$ to approximately 3.2 for $n = 10$, consistent with the $\sqrt{n}$ scaling.

The optimal MCP (green solid line) exhibits nonmonotonic behavior. It initially approaches $\sqrt{n-1}$, decreases in the shallow-charging regime, and then rises rapidly beyond the equal-population point in the deep-charging regime, and finally meets the DCP plateau at full charge. As the number of battery cells increases, the minimum of the MCP advantage curve rises, and the MCP curve progressively approaches the DCP curve. This behavior originates from the time dependence of the passive-state energy. In the shallow-charging regime, the ergotropy is proportional to the energy gap between the maximally and the first excited state. This energy gap is relatively narrow for small $n$, leaving a portion of the injected energy stored as the passive state. As $n$ increases, this energy gap widens and the performance difference between MCP and DCP decreases. Beyond the equal-population point, the optimal MCP and DCP exhibit the same rate of change in internal energy. However, the passive-state energy decreases during the MCP charging, thereby generating additional ergotropy and allowing the optimal MCP to reach DCP plateau at full charge.

The Dicke RWA (dot-dash marked by circles) and Dicke full (dotted) curves remain below $\Gamma \lesssim 0.7$ in all three panels. Thus, although the Dicke interaction generates correlations, it does not produce a charging-power advantage under the adopted resource constraint.

Our numerical results reproduce the $\sqrt{n}$ scaling of the optimal DCP, which is consistent with the collective-charging enhancement obtained in Ref. [19]. In that work, Campaioli *et al.* use parallel charging, rather than our NQC benchmark, as the reference and obtain the same scaling under an interaction-fluctuation constraint. This agreement should nevertheless not be interpreted as an identification of the two frameworks. Their advantage quantifies the improvement of collective charging over parallel charging, whereas our $\Gamma$ compares the actual charging power with the maximum power attainable by protocols that generate no quantum correlations under the same energy fluctuation constraint. Moreover, in our framework the optimal DCP saturates the GCP bound, so that it is optimal not only within the DCP class but also among the GCPs covered by that bound. The optimal MCP proposed here traces the same geometric path as the anharmonic bosonic QB in Ref. [5]. This shared geometry, however, does not by itself determine the QCA. The bosonic model contains a harmonic-oscillator battery and charger, whereas the optimal MCP charges $n$ two-level cells. This difference in physical implementations leads to different QCAs. Correspondingly, Example 1 in the main text finds no QCA, whereas the optimal MCP demonstrates QCA for the optimal MCP by exceeding the attainable NQC benchmark. For the Dicke battery, the absence of a correlation-induced enhancement is qualitatively consistent with the bound on the charging power derived by Julià-Farré et al. [20]. Their bound, $P(t)^2 \leq \Delta H_b(t)^2 \mathcal{F}(t)$, relates the charging power to the battery-energy variance and the Fisher information characterizing the state evolution in the energy eigenspace. In the weak-coupling regime and under their thermodynamic coupling normalization, this bound scales linearly with $n$, thereby excluding a superextensive charging-power scaling. However, this linear scaling alone does not exclude a QCA under our NQC-based definition. Moreover, the valid of the bound as an indicator of the actual charging power does not carry over to the strong-coupling regime. There, the enhanced battery-energy variance leads to a superextensive bound, although the bound is far from saturated and the numerically evaluated power remains approximately extensive. As emphasized in Ref. [21], a bound that is not saturated may lie far above the actual charging power and therefore cannot by itself certify a QCA. Our numerical results, obtained under a unified energy-fluctuation constraint, avoid this ambiguity by directly comparing the actual charging power with an attainable NQC benchmark. According to our numerical result, both the full Dicke interaction and its rotating wave approximation counterpart exhibit no QCA for the system sizes considered, $n < 10$. Furthermore, within the rotating wave approximation, the Dicke model exhibits no QCA during the early stage of charging under our framework.

# IV. A DERIVATION OF EVALUATING FRAMEWORK FOR QUANTUM ADVANTAGE UNDER THE SPECTRUM WIDTH CONSTRAINT

In this section, we provide an evaluation framework for quantum advantage under the spectrum width constraint of the charging Hamiltonian. For completeness, we redeclare both the fairness-based constraints that the charging protocols must meet.

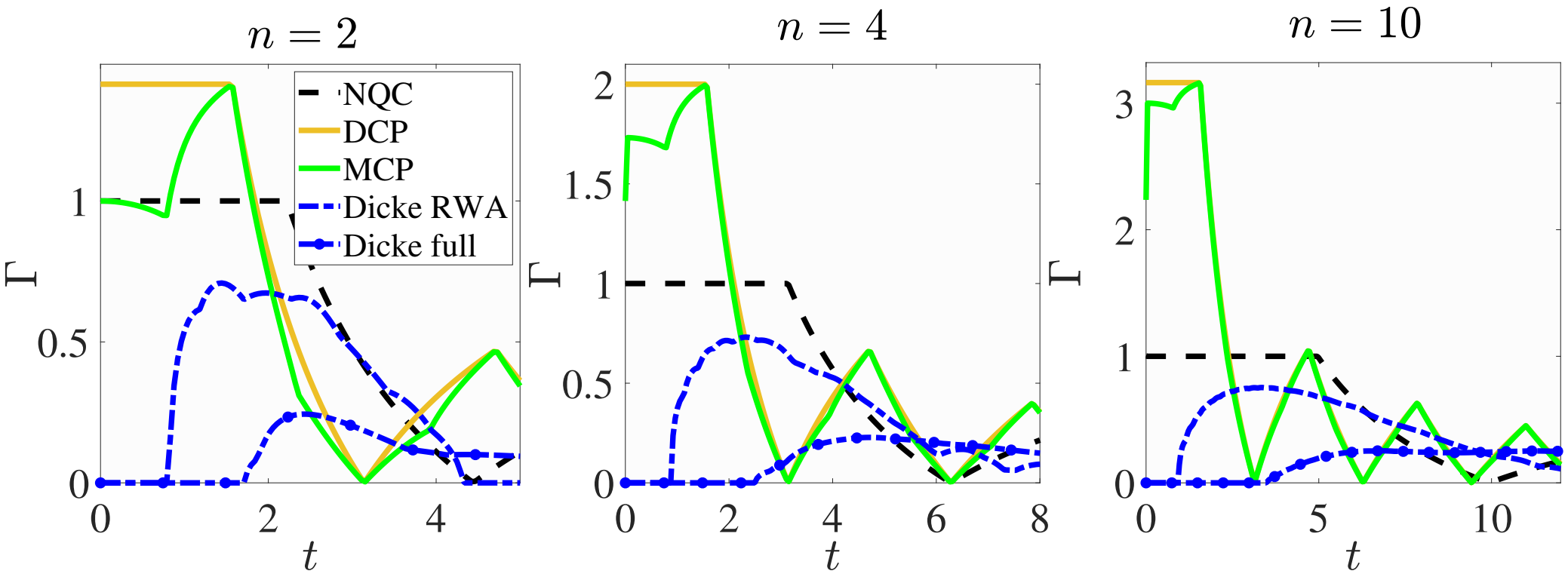


FIG. 1. Quantum advantage at different charging time $t$ for $n = 2, 4, 10$ cells. The gold solid lines, green solid lines, blue dot-dashed lines (with circle mark), blue dotted lines without mark, and black dashed lines correspond to the DCP, MCP, Dicke model with RWA, Dicke model without RWA, and the optimal NQC protocol, respectively. The energy fluctuation limit is set to $V_{\max} = 2$ for all protocols.

(i) The excited energy of each cell is bounded by

$$\frac{\mathrm{Tr}\Pi^{\alpha}\rho_b\left[H_b^{\alpha} - \mathbb{I}_b^{\alpha}E_0^{\alpha}\right]}{\mathrm{Tr}\Pi^{\alpha}\rho_b} \leq E_{\max}^{\alpha} - E_0^{\alpha}, \tag{168}$$

where $\Pi^{\alpha} = \mathbb{I}^{\alpha} - \Pi_0^{\alpha}$ and $\Pi_0^{\alpha}$ denote the projection operator onto the excited-state and the ground-state subspace for the $\alpha-$th single cell.

(ii-b) The spectrum width of the charging Hamiltonian $V$ is bounded by

$$\|V\| \leq V_{\max}, \tag{169}$$

where $\|X\| = \lambda_{\max}(X) - \lambda_{\min}(X)$ denotes the difference of the maximum and minimum eigenvalues of any Hermitian operator $X$.

By using the fact that $(\Delta V)^2 \leq \frac{1}{2}\|V\|$ [3], the charging power bound in Eqs. (44,95,125) for different charging protocols can be immediately extended to the present constraints as follows.

**Theorem 6 (NQC bound under constraint (ii-b).-** The charging power of any NQC protocol under the above constraints (i) and (ii-b) is upper bounded by

$$P_{nqc}(t) \leq P_{\max}^{nqc} = \frac{V_{\max}W(t)}{2\sqrt{n}\arcsin\sqrt{W(t)/W_{\max}}}, \tag{170}$$

where $W(t)$ is the transient ergotropy. The maximum power can be achieved by the non-local charging Hamiltonian

$$\tilde{V} = i\left[\left|\dot{\Psi}(t)\right\rangle\left\langle\Psi(t)\right| - h.c.\right] \tag{171}$$

with $|\Psi(t)\rangle = \otimes\,|\Psi^{\alpha}(t)\rangle$ and $|\Psi^{\alpha}(t)\rangle = \cos\left(\frac{V_{\max}t}{2\sqrt{n}}\right)|E_0^{\alpha}\rangle + \sin\left(\frac{V_{\max}t}{2\sqrt{n}}\right)|E_{\max}^{\alpha}\rangle$.

**Proof.-** Replace the inequality chain $\Delta V \leq V_{\max}$ as $\Delta V \leq \|V\|/2 \leq V_{\max}/2$ in Eq. (61), the NQC bound for the constraint (ii-b) is immediately obtained. Then we show that the charging Hamiltonian Eq. (171) saturates the NQC bound. Let us first check the spectrum width of $V$. Note that $|\Psi(t)\rangle$ and $\left|\dot{\Psi}(t)\right\rangle$ are orthogonal to each other

$$\begin{aligned}
&\left\langle\dot{\Psi}(t)\right|\left.\Psi(t)\right\rangle = \sum_{\alpha=1}^{n}\left\langle\dot{\Psi}^{\alpha}(t)\right|\left.\Psi^{\alpha}(t)\right\rangle \\
=&\frac{V_{\max}}{\sqrt{n}}\sum_{\alpha=1}^{n}\left[-\sin\left(\frac{V_{\max}t}{2\sqrt{n}}\right)\langle E_0^{\alpha}| + \cos\left(\frac{V_{\max}t}{2\sqrt{n}}\right)\langle E_{\max}^{\alpha}|\right]\cdot\left[\cos\left(\frac{V_{\max}t}{2\sqrt{n}}\right)|E_0^{\alpha}\rangle + \sin\left(\frac{V_{\max}t}{2\sqrt{n}}\right)\langle E_{\max}^{\alpha}\rangle\right] = 0,
\end{aligned} \tag{172}$$

hence $\tilde{V}$ take a form of the Pauli operator $\tilde{V} = c\sigma_y$ in the two-level subspace spanned by the normalized $|\Psi(t)\rangle$ and $\frac{\left|\dot{\Psi}(t)\right\rangle}{c}$ with

$$c = \sqrt{\left\langle\dot{\Psi}(t)\left|\dot{\Psi}(t)\right.\right\rangle} = \sqrt{\langle\Psi(t)|V^2|\Psi(t)\rangle} = \frac{V_{\max}}{2}. \tag{173}$$

We have $\|V\| = \left\|\tilde{V}\right\| = 2c = V_{\max}$. Acting $\tilde{V}$ on $|\Psi(t)\rangle$, we have

$$\tilde{V} |\Psi(t)\rangle = i \left|\dot{\Psi}(t)\right\rangle, \tag{174}$$

which (174) yields that $|\Psi(t)\rangle$ satisfying the initial condition $|\Psi(0)\rangle = |E_0\rangle$ is the solution of the equation $\frac{d}{dt}\left|\tilde{\Psi}_b(t)\right\rangle = -i\tilde{V}\left|\tilde{\Psi}_b(t)\right\rangle$, then the ergotropy of the battery can be calculated as

$$\begin{aligned}
W(t) =& \langle\Psi_b(t)| H_b |\Psi_b(t)\rangle - E_0 = \left\langle\tilde{\Psi}_b(t)\right| H_b \left|\tilde{\Psi}_b(t)\right\rangle - E_0 = \langle\Psi(t)| H_b |\Psi(t)\rangle - E_0 \\
=& \sum_{\alpha=1}^{n} \langle\Psi_b^\alpha(t)| H_b^\alpha |\Psi_b^\alpha(t)\rangle - E_0 = \sum_{\alpha=1}^{n} \left[ E_0^\alpha \cos^2\left(\frac{V_{\max}t}{2\sqrt{n}}\right) + E_{\max}^\alpha \sin^2\left(\frac{V_{\max}t}{2\sqrt{n}}\right) - E_0^\alpha \right] \\
=& \sum_{\alpha=1}^{n} (E_{\max}^\alpha - E_0^\alpha) \sin^2\left(\frac{V_{\max}t}{2\sqrt{n}}\right) = W_{\max} \sin^2\left(\frac{V_{\max}t}{2\sqrt{n}}\right).
\end{aligned} \tag{175}$$

Solving for the charging time $t$ yields

$$t = \frac{2\sqrt{n}\arcsin\sqrt{W(t)/W_{\max}}}{V_{\max}}, \tag{176}$$

resulting in the charging power $P(t) = W(t)/t = P_{\max}^{nqc}$. □

We emphasize that the Hamiltonian of the optimal NQC given by Eq. (171) is non-local. Despite generating the same dynamics for the battery as the local Hamiltonian in Eq. (45), the two Hamiltonians differ in spectrum width, with that of the local Hamiltonian being a factor of $\sqrt{n}$ larger than that of the non-local one. Therefore, under the constraint (ii-b), the non-quantum-advantage benchmarks defined in terms of the local operations differ from that based on the charging processes without quantum correlation. Interestingly, even though this benchmark is based on local operations, the charging power limit for the NQC protocol does not correspond to a synchronous charging protocol, as will be discussed at the end of this section.

It now suffices to define the quantum advantage in charging power under the constraints (i) and (ii-b), based on the attainable NQC bound given by Eq. (170).

**Definition 2.**-The quantum advantage of a charging protocol with the expected ergotropy $W(t)$ at time $t$, can be measured by the extent to which the ratio $\Gamma$ of its charging power $P(t)$ and the NQC bound exceeds 1 with

$$\Gamma = \frac{P(t)}{P_{\max}^{nqc}} = \frac{2\sqrt{n}\arcsin\sqrt{W(t)/W_{\max}}}{V_{\max}t}. \tag{177}$$

For a given charging protocol, quantum advantage $\Gamma$ is a function of the instantaneous ergotropy. Quantum advantage is exhibited during charging process if and only if $\Gamma > 1$, in which the charging power exceeding the limit for protocols without quantum correlation. The following theorem presents the limit of the charging power gain that can be obtained through quantum correlation.

**Theorem 7 (GCP bound under constraint (ii-b)).-** For a GCP governed by the total Hamiltonian in Eq. (5), provided that the battery gains an amount of ergotropy $W(t)$, the charging power limit is upper bounded as

$$P(t) \leq P_{\max}(t) = \frac{V_{\max}W(t)}{2\arcsin\sqrt{W(t)/W_{\max}}}. \tag{178}$$

Hence the maximal quantum advantage of the GCP is given by

$$\Gamma \leq \Gamma_{\max} = \sqrt{n}. \tag{179}$$

**Proof.-** Replace the inequality chain $\Delta V \leq V_{\max}$ as $\Delta V \leq \|V\|/2 \leq V_{\max}/2$ in Eq. (101), the GCP bound for the constraint (ii-b) is immediately obtained. □

**Theorem 8.-** The GCP bound under the constraints (i) and (ii-b) can be attained by the direct charging interaction

$$V_{opt} = \frac{V_{\max}}{2}\left[e^{i(W_{\max}t-\pi/2)}|E_0\rangle\langle E_{\max}| + h.c.\right]. \tag{180}$$

**Proof.-** The derivation of the GCP bound is completely consistent under the constraints (ii) and (ii-b), except for the inequality chains used at the end, namely $\Delta V \leq V_{\max}$ for (ii) and $\Delta V \leq \frac{1}{2}\|V\| \leq \frac{1}{2}V_{\max}$ for (ii-b). Under the constraint (ii-b), saturating the GCP bound additionally requires that the energy fluctuation of the charging Hamiltonian attain half of the spectrum width. In the proof of Theorem 4, it is shown that the energy fluctuation $\Delta V[\rho_{bc}]$ equals $V_{\max}/2$ when driven by $V_{opt}$. In addition, $V_{opt}$ is a Pauli operator acting on the two-level subspace spanned by the ground state and the maximally excited state, so that $\|V_{opt}\| = V_{\max}$ is immediately obtained through simple calculation. That is, during charging process, the energy fluctuation precisely attains half of the spectrum width, thereby saturating the GCP bound under the constraint (ii-b). $\square$

Thus, our framework for evaluating the quantum advantage based on the constraint of spectrum width of the charging Hamiltonian has been established.

The NQC protocols mentioned above are defined at the process level. Even if the charging Hamiltonian contains non-local components across subsystems, as in Eq. (171), a protocol still belongs to the class of NQC protocols as long as no quantum correlation is generated during charging. On the other hand, NQC protocols can also be understood at the operational level, leading to a change in quantum advantage. For example, we define a local charging protocol whose charging Hamiltonian takes the form of $V = \sum_{\alpha}^{n} V_b^{\alpha} \otimes \mathbb{I}_c$, where $V_b^{\alpha}$ acts only on the Hilbert space of the $\alpha-$th cell. Within this framework, we adopt the optimal local charging protocol as the NQC benchmark, and one can find that the charging power of the NQC protocols has an attainable upper bound given as follows.

**Theorem 9 (LCP bound under the constraint (ii-b)).-** The charging power of any local charging protocol under the constraint (i) and (ii-b) is upper bounded by

$$P_{lcp}(t) \leq P_{lcp}^{*}(t) = \frac{V_{\max} W(t)}{2m^{*} \arcsin \sqrt{\frac{nW(t)}{m^{*}W_{\max}}}}, \tag{181}$$

where $m^{*}$ denotes the optimal number of charged cells. Defining $\bar{W} = W(t)/W_{\max}^{\alpha}$, it is given by $m^{*} \in \arg\min_{m \in \mathbb{Z}_{+},\, \bar{W} \leq m \leq n} m \arcsin \sqrt{\bar{W}/m}$. The upper bound of Eq. (181) can be achieved by the local Hamiltonian

$$V_b^{\alpha} = \frac{V_{\max}}{2m^{*}} \left[ \sigma_y^{\alpha} \cos\left(W_{\max}^{\alpha} t\right) + \sigma_x^{\alpha} \sin\left(W_{\max}^{\alpha} t\right) \right] \tag{182}$$

for $\alpha = 1, 2, ..., m^{*}$. As for $\alpha > m^{*}$, let $V_b^{\alpha} = \mathbb{I}_b^{\alpha}$.

**Proof.-** Driven by a local charging Hamiltonian, state of the $\alpha-$th cell evolves along unitary trajectory $\rho_b^{\alpha}(t)$ begins with the ground state $\rho_b^{\alpha}(0) = |E_0^{\alpha}\rangle \langle E_0^{\alpha}|$ within its own Hilbert space. Under the constraint (i), we have

$$W\left[\rho_b^{\alpha}(t)\right] = \mathrm{Tr}\rho_b^{\alpha} H_b^{\alpha} - E_0^{\alpha} = \sum_{j \geq 1} \left(E_j^{\alpha} - E_0^{\alpha}\right) p_j^{\alpha} \leq \left(E_{\max}^{\alpha} - E_0^{\alpha}\right)(1 - p_0^{\alpha}). \tag{183}$$

Inverting the energy-population relation yields

$$p_0^{\alpha} \leq 1 - \frac{W\left[\rho_b^{\alpha}(t)\right]}{W_{\max}^{\alpha}} \equiv 1 - \frac{W^{\alpha}(t)}{W_{\max}^{\alpha}}. \tag{184}$$

By the monotonicity of the inverse cosine function, we obtain the following inequality chain for each cell, connecting the ergotropy to the Bures distance,

$$\begin{aligned}
\arcsin \sqrt{\frac{W^{\alpha}(t)}{W_{\max}^{\alpha}}} &= \arccos \sqrt{1 - \frac{W^{\alpha}(t)}{W_{\max}^{\alpha}}} \leq \arccos \sqrt{p_0^{\alpha}(t)} = D\left[\rho_b^{\alpha}(0), \rho_b^{\alpha}(t)\right] \\
&= D\left[\tilde{\rho}_b^{\alpha}(0), \tilde{\rho}_b^{\alpha}(t)\right] \leq \int_0^t ds \Delta \tilde{V}_b^{\alpha}\left[\tilde{\rho}_b^{\alpha}(s)\right] \leq \int_0^t ds \frac{\|V_b^{\alpha}\|}{2}.
\end{aligned} \tag{185}$$

Summing the above inequality over all the battery cells, we obtain

$$\sum_{\alpha=1}^{n} \arcsin \sqrt{\frac{W^{\alpha}(t)}{W_{\max}^{\alpha}}} \leq \frac{1}{2} \int_0^t ds \sum_{\alpha=1}^{n} \|V_b^{\alpha}\|. \tag{186}$$

In fact, since $\left[V_b^{\alpha}, V_b^{\beta}\right] = 0$ for $\forall \alpha, \beta = 1, ..., n$, the operators $V_b^{\alpha}$ can be diagonalized simultaneously, and their common eigenstates take the form of tensor products of the eigenstates in the Hilbert space of each cell. In particular,

the eigenstate of $V$ related to its maximum (minimum) eigenvalue is the tensor product of the eigenstates of $V_b^\alpha$ associated with their respective maximum (minimum) eigenvalues,

$$\left|V_{\text{max(min)}}\right\rangle = \otimes_{\alpha=1}^{n} \left|V_{\text{max(min)}}^{\alpha}\right\rangle \tag{187}$$

with $V_b^\alpha \left|V_{\text{max(min)}}^{\alpha}\right\rangle = \lambda_{\text{max(min)}}(V_b^\alpha) \left|V_{\text{max(min)}}^{\alpha}\right\rangle$. Indeed,

$$V \left|V_{\text{max(min)}}\right\rangle = \sum_{\alpha=1}^{n} V_b^\alpha \left|V_{\text{max(min)}}\right\rangle = \left(\sum_{\alpha=1}^{n} \lambda_{\text{max(min)}}(V_b^\alpha)\right) \left|V_{\text{max(min)}}\right\rangle. \tag{188}$$

Hence $\|V\| = \sum_{\alpha=1}^{n} \lambda_{\max}(V_b^\alpha) - \sum_{j=1}^{n} \lambda_{\min}(V_b^\alpha) = \sum_{j=1}^{n} \|V_b^\alpha\|$. Substituting the equality into Eq. (186) and applying the constraint $\|V\| \leq V_{\max}$, we obtain the following lower bound on the charging time,

$$t \geq \frac{2\sum_{\alpha=1}^{n} \arcsin \sqrt{\frac{W^\alpha(t)}{W_{\max}^\alpha}}}{V_{\max}}. \tag{189}$$

Now the problem turns to find a lower bound for the numerator in Eq. (189) at a fixed total ergotropy $W(t) = \sum_{\alpha=1}^{n} W^\alpha(t)$. For notational convenience, we introduce the normalized quantities $\bar{W} = W(t)/W_{\max}^\alpha \in [0, n]$ and $\bar{W}^\alpha = W^\alpha(t)/W_{\max}^\alpha \in [0, 1]$, together with $h(x) = \arcsin \sqrt{x}$. The optimization problem then reads. For a fixed $\bar{W}$, minimize $\sum_{\alpha=1}^{n} h\left(\bar{W}^\alpha\right)$ over $\left(\bar{W}^1, \bar{W}^2, ..., \bar{W}^n\right) \in \mathbb{R}^n$ subject to $0 \leq \bar{W}^\alpha \leq 1$ and $\sum_{\alpha=1}^{n} \bar{W}^\alpha = \bar{W}$.

The key to solving the above optimization problem lies in utilizing the monotonicity and concavity of function $h(x)$, which is strictly increasing on $x \in [0, 1]$, strictly concave on $x \in [0, 1/2)$, and strictly convex on $x \in [1/2, 1]$, as follows from $h'(x) = 1/\left(2\sqrt{x(1-x)}\right) > 0$ together with

$$h''(x) = \frac{2x-1}{4\left[x(1-x)\right]^{\frac{3}{2}}} \begin{cases} < 0 & \text{if } x \in [0, 1/2) \\ > 0, & \text{if } x \in (1/2, 1]. \end{cases} \tag{190}$$

By the lemma 2 given in the setup section, the minimum of $\sum_{\alpha=1}^{n} h\left(\bar{W}^\alpha\right)$ is attained by charging exactly $m \geq \bar{W}$ cells with equal ergotropy $\bar{W}^\alpha = \bar{W}/m$, while the remaining cells stay empty, and the minimum value is

$$\min_{m \in \mathbb{Z}^+, m \in \left[\bar{W}, n\right]} mh(\bar{W}/m). \tag{191}$$

To illustrate this point, we assume that $m$ cells are selected for charging, while the remaining $n - m$ cells remain empty. Subsequently, we allocate the energy of each cell according to the Lemma 2 to pursue a lower objective $\sum_{\alpha=1}^{m} h\left(\bar{W}^\alpha\right)$. First, any two charged cells must together hold at least one fully charged ergotropy, i.e., $\bar{W}^\alpha + \bar{W}^\beta \geq 1$ for any $\alpha, \beta$ such that $\bar{W}^\alpha, \bar{W}^\beta > 0$, since otherwise concentrating their combined charge into a single cell

$$\left(\bar{W}^\alpha, \bar{W}^\beta\right) \to \left(\bar{W}^{\alpha'}, \bar{W}^{\beta'}\right) \equiv \left(0, \bar{W}^\alpha + \bar{W}^\beta\right) \tag{192}$$

would strictly reduce the objective while preserving the total ergotropy. This contradicts the optimality of the original allocation. Second, there exists an optimal allocation in which every positive component satisfies $\bar{W}^\alpha \geq 1/2$. Indeed, suppose that $0 < \bar{W}^\alpha < 1/2$. Since $m \geq 2$, there must be another positive component $\bar{W}^\beta$. By the first property, $\bar{W}^\alpha + \bar{W}^\beta \geq 1$. According to Lemma 2, replacing this pair with an equal allocation,

$$\left(\bar{W}^\alpha, \bar{W}^\beta\right) \to \left(\bar{W}^{\alpha'}, \bar{W}^{\beta'}\right) \equiv \left(\frac{\bar{W}^\alpha + \bar{W}^\beta}{2}, \frac{\bar{W}^\alpha + \bar{W}^\beta}{2}\right) \tag{193}$$

does not increase the objective function, and both resulting components satisfy $\bar{W}^{\alpha'}, \bar{W}^{\beta'} \geq 1/2$. Repeating this procedure if necessary, we obtain an optimal allocation in which all positive components lie in the convex interval $x \in [1/2, 1]$, where $h''(x) \geq 0$. By Jensen's inequality, we have

$$\sum_{\alpha=1}^{m} h\left(\bar{W}^\alpha\right) \geq mh\left(\frac{\sum_{\alpha=1}^{m} \bar{W}^\alpha}{m}\right) = mh\left(\frac{nW}{mW_{\max}}\right) \geq \min_{m \in \mathbb{Z}^+, m \in [\bar{W}, n]} \left[mh\left(\frac{nW}{mW_{\max}}\right)\right]. \tag{194}$$

For any integer $m$ satisfying $\bar{W} \leq m \leq n$, the equal allocation $\bar{W}^{\alpha} = \bar{W}/m$ for $m$ cells, with all remaining components set to zero, is feasible and attains the corresponding value $mh(\bar{W}/m)$. Hence, the lower bound in Eq. (194) is attainable. In particular, the case $m = 1$ trivially satisfies the above inequality. The saturation condition of the Jensen inequality indicates that the equal distribution of energy among these cells is optimal. When $\bar{W} > 1$, that is, the required ergotropy is greater than one unit, leading to $m \geq 2$, each charged cell receives approximately 84.5% of its individual capacity. The number of charged cells achieving the minimum in Eq. (194) is denoted as $m^*$ for the sake of convenience of expression.

Combining Eqs. (189,194), we obtain the charging power limit for the local charging protocols as Eq. (181), which is attained by driving $m^*$ cells via the local Hamiltonian in Eq. (182), and leaving the remaining $n - m^*$ cells idle. Under this driving the ergotropy of each charged cell is $W^{\alpha}(t) = W^{\alpha}_{\max} \sin^2 [V_{\max} t/(2m^*)]$, which yields a charging time

$$t = \frac{2m^*}{V_{\max}} \arcsin \sqrt{\frac{nW(t)}{m^* W_{\max}}} \tag{195}$$

and therefore $P_{lcp}(t) = W(t)/t = P^*_{lcp}$. $\square$

We can now define the quantum advantage measure as the ratio of the charging power under a given protocol and the optimal local charging protocol as

$$\Gamma^* = \frac{P}{P^*_{lcp}} = \frac{2m^* \arcsin \sqrt{nW(t)/(m^* \left\| H_b \right\|)}}{V_{\max} t}. \tag{196}$$

From Eq. (178), the optimal charging time is given by $t = 2 \arcsin \sqrt{W/W_{\max}}/V_{\max}$, substituting it into Eq. (196) yields the bound

$$\Gamma^* \leq \Gamma^*_{\max} = \frac{m^* \arcsin \sqrt{nW(t)/(m^* \left\| H_b \right\|)}}{\arcsin \sqrt{W/\left\| H_b \right\|}}. \tag{197}$$

In the early charging stage, $W/W^{\alpha}_{\max} \leq 1$, so that $m^* = 1$ and $\Gamma^*_{\max} \approx \sqrt{n}$. At full charge, $m^* = n$ and hence $\Gamma^*_{\max} = n$, while the process-level NQC benchmark under the same spectral-width constraint yields only $\Gamma_{\max} = \sqrt{n}$. The theoretical upper bound of the quantum advantage is thus a function of the total ergotropy under the spectrum width constraint, when the NQC benchmark is defined at an operational level.

---


\end{document}